\documentclass[a4paper,12pt]{article}
\usepackage{graphicx}
\usepackage{multirow}
\usepackage{bbm}
\usepackage[labelfont=bf,font=normalsize]{caption}
\usepackage{float}
\usepackage{footnote}
\usepackage{amssymb}
\usepackage{pifont}
\usepackage{natbib}
\usepackage{mathpazo}
\usepackage{import}
\usepackage{dsfont}
\usepackage{enumerate}
\usepackage{lscape}
\usepackage{epsfig}
\usepackage[utf8]{inputenc}
\usepackage[OT1]{fontenc}
\usepackage[T1]{fontenc}

\usepackage[margin=1in]{geometry}
\usepackage[doublespacing]{setspace}

\usepackage{color}
\usepackage{mdframed}
\usepackage{tikz}
\usepackage{tkz-graph}
\usepackage[bottom,flushmargin]{footmisc}
\usepackage{subcaption}  
\usepackage{times}
\usepackage{fancyhdr,graphicx,amsmath,amssymb}
\usepackage[ruled,vlined]{algorithm2e}
\usepackage{mathtools}
\usepackage{amsmath}
\usepackage{amsthm}
\usepackage{thmtools}
\usepackage{calrsfs}
\usepackage{booktabs}

\makeatletter
\newcommand*\bigcdot{\mathpalette\bigcdot@{.5}}
\newcommand*\bigcdot@[2]{\mathbin{\vcenter{\hbox{\scalebox{#2}{$\m@th#1\bullet$}}}}}
\makeatother
\usepackage{authblk}
\usepackage{setspace}
 \newcommand{\be}{\begin{equation}}
\newcommand{\ee}{\end{equation}}
\newcommand{\E}{\mathbb{E}}
\newtheorem{assumption}{Assumption}
\newcommand{\pbar}{\overline{p}}

\newcommand{\cbar}{\overline{c}}
\newcommand{\kbar}{\bar\kappa}

\DeclareMathAlphabet{\pazocal}{OMS}{zplm}{m}{n}
\allowdisplaybreaks

\usepackage{pgfplots}
\pgfplotsset{compat=1.16}
\definecolor{below}{rgb}{0.75,0.85,0.97}
\definecolor{belowcx}{rgb}{0.52,0.68,0.91}
\definecolor{above}{rgb}{0.98,0.82,0.74}
\definecolor{abovecx}{rgb}{0.93,0.64,0.52}
\definecolor{straddle}{rgb}{0.55,0.47,0.82}
\definecolor{thresh}{rgb}{0.16,0.47,0.84}
\newcommand{\extfig}[2][]{\IfFileExists{#2}{\includegraphics[#1]{#2}}{\framebox[0.95\linewidth]{\parbox[c][0.2\textheight][c]{0.85\linewidth}{\centering\footnotesize Figure file \nolinkurl{#2} not found.}}}}
\usepackage[hyperfootnotes=false]{hyperref}
 \hypersetup{colorlinks=true,
 linkcolor=blue,
 citecolor=blue,
 filecolor=black,
 urlcolor=black,
 pdfstartview={Fit},
pdfpagemode=UseNone
 }
\usepackage{cleveref}

\declaretheoremstyle[
  headfont=\normalfont\scshape,
  numbered=unless unique,
  bodyfont=\normalfont,
  spaceabove=1em,
  spacebelow=1em,
]{exmpstyle}

\newcommand{\defeq}{\vcentcolon=}

\def\ee{\mathsf{e}}

\usepackage[mathlines]{lineno}

\newtheorem{prop}{Proposition}
\newtheorem{lemma}{Lemma}
\theoremstyle{definition}
\newtheorem{definition}{Definition}[section]

\newtheorem{corollary}{Corollary}

\title{Unpacking Persistent Liquidity Traps\thanks{Corresponding author: Jordan Roulleau-Pasdeloup: \href{mailto:jordan.roulleau@gmail.com}{jordan.roulleau@gmail.com}.}}
\author[1]{Haochun Ma}
\author[2]{Jordan Roulleau-Pasdeloup}
\author[3]{Zhongxi Zheng}

\affil[1]{National University of Singapore}
\affil[2]{Banque de France}
\affil[3]{National University of Singapore}
\date{\today}

\begin{document}
\begin{titlepage}
\maketitle
\thispagestyle{empty}

\abstract{
We derive an analytical framework for persistent liquidity traps/interest rate pegs that nests a number of existing contributions as special cases. We use it to clarify that persistent liquidity traps in standard New Keynesian models are potentially unstable, unless a suitable inflation rate upon exit is selected. We show however that the ``reversal puzzle'' highlighted in \cite{carlstrom2015inflation} cannot be cured by a suitable inflation promise upon exit. To guide future work, we develop a model with inflation inertia and consumption habits to explicitly map the different possibilities that one can expect beyond those documented in the existing literature.}
\vspace{.5cm}\\
\noindent{\bfseries JEL Codes: E32, E43, E52, E63} \\
\noindent{\bfseries Keywords: Truncated Markov Chain, Effective Lower Bound, Fiscal Policy} \\
\end{titlepage}

\section{Introduction}
\label{sec:intro}

Standard New Keynesian models give conflicting policy recommendations in a persistent liquidity trap; or do they? In a recent contribution, \cite{Ma2026clearing} show that using a truncated Markov chain shock gives consistent policy recommendations regardless of the persistence of the liquidity trap. Focusing on the effects of public consumption, they show that, when inflation returns to its steady state upon exit (whether exit is random or forced by the truncation), the negative effect on private consumption at the Zero Lower Bound in \cite{mertens2014fiscal} (which conflicts with the positive effect in \cite{eggertsson2011fiscal}) does not arise as the limit of the truncated economies: private consumption necessarily increases. However, \cite{Ma2026clearing} also find that, for a sufficiently persistent liquidity trap, this effect becomes arbitrarily large as the truncation horizon grows. Should we conclude from this that the possibility of consumption being crowded out in a liquidity trap should be discarded? And how do these findings relate to the other puzzling feature of interest rate pegs documented in the literature, like the reversals in \cite{carlstrom2015inflation} or the "forward guidance puzzle" (henceforth FG puzzle) in \cite{Del2023forward}?

To answer these questions, we build on the framework developed in \cite{Cochrane2017new}, who considers a \textit{deterministic} peg for the nominal interest rate and focuses on equilibrium selection.\footnote{As in \cite{Cochrane2017new}, we can always map the pegged interest rate to a Taylor-type rule with a suitably defined inflation target.} Since the interest rate follows a peg, there are multiple equilibria returning to the steady state, which opens the door to equilibrium selection. We extend that framework to a \textit{stochastic} peg at the Effective Lower Bound (henceforth ELB) with a finite maximum duration.\footnote{We focus on a peg at the ELB because this has been the focus of most of the recent literature, but our results hold for a generic peg.} More precisely, we assume that the interest rate follows a standard two-state absorbing Markov chain with persistence $p\in(0,1]$ for a maximum duration of $\ell\geq 1$ periods. If the Markov chain is not back to its absorbing state after $\ell$ periods, then it is forced to.\footnote{This is the process that has been used in \cite{eggertsson2003optimal} as well as \cite{eggertsson2021toolkit} to approximate a standard absorbing Markov chain, and it is the ``hybrid'' exit studied by \cite{carlstrom2014fiscal}, who however pin down the post-exit equilibrium with a Taylor rule. Assuming $p=1$ transforms it into a deterministic peg as in \cite{Werning2011managing}, \cite{Cochrane2017new} and \cite{carlstrom2015inflation}.} Upon exit, the central bank promises an inflation rate, and our main object of interest is the impact allocation as $\ell\to\infty$ for which the shock follows the standard, un-truncated Markov chain considered in the literature. The main insight that we exploit in the paper is that even if the shock follows a stable stochastic process as $\ell\to\infty$, this may fail to be the case for the endogenous variables of the model. This instability also potentially carries over to the effects of fiscal policy at the ELB, which may become arbitrarily large.

To make this insight concrete, we embed this peg in a New Keynesian model with external consumption habits, price indexation and a non-forward looking Phillips curve, which we obtain from Rotemberg adjustment costs that penalize deviations of a firm's price from the (indexed) previous period's aggregate price level. Following \cite{Cochrane2017new}, we work with a framework where the inflation promise is fixed and doesn't depend on $\ell$. This class of models has a feature that buys us a lot of tractability: the Euler equation is the only forward-looking equilibrium condition. As a consequence, the only exit promise that can keep the impact allocation finite as $\ell\to\infty$ can be derived in closed form. With this model in hand, we start by studying the special case without habits or indexation, which boils down to the standard New Keynesian model studied in, among others, \cite{eggertsson2011fiscal} and \cite{mertens2014fiscal}.

Following the existing literature, we leverage the fact that there exists a critical persistence $\pbar\in (0,1)$ that separates fundamental- from expectations-driven liquidity traps.\footnote{This is the same threshold derived in \cite{eggertsson2011fiscal} as well as \cite{bilbiie2022neo}, and the log-linear counterpart of what \cite{Eggertsson2019loglinear} call the ``bifurcation point''.} Given the results in \cite{Ma2026clearing}, expectations-driven liquidity traps do not arise in our framework. As a result, we use the following terminology: whenever $p<\pbar$, we say that the liquidity trap is \textit{subcritical}. Whenever $p>\pbar$ we say that the liquidity trap is \textit{supercritical}.\footnote{In the existing literature, it is somewhat common to use $p>\pbar$ to cover the very persistent liquidity trap in Japan. This is because, in the standard New Keynesian model, $\pbar$ is usually close to 1 for standard calibrations. We refrain from associating $p>\pbar$ with a very persistent liquidity trap because in a model with endogenous persistence the value of $\pbar$ can be quite low.} According to this terminology, our results in \cite{Ma2026clearing} show that supercritical liquidity traps are unstable under the standard assumption that inflation returns to zero upon exit.

The first main result of this paper is to show that the instability of supercritical liquidity traps is unequivocally tied to an equilibrium selection choice. Indeed, we prove that, in the standard New Keynesian model and among inflation promises that do not depend on the maximum duration $\ell$, there exists a unique one that guarantees a finite impact allocation as $\ell\to\infty$. In addition, selecting the right inflation upon exit also sheds some light on the puzzling fact that government spending crowds out private consumption at the ELB in \cite{mertens2014fiscal}. More precisely, for inflation to remain bounded at the onset of the liquidity trap with higher government spending, the central bank has to promise a \textit{lower} inflation rate upon exit. This raises the real interest rate during the peg, an effect that propagates back to the onset of the liquidity trap and overturns the effects of higher government spending. Private consumption is therefore crowded out because of the implicit promise to lower inflation upon exit, not because of new mechanisms. In fact, the same spending-contingent promise delivers the same negative multiplier below the threshold: persistence only determines which exit rules are compatible with a finite impact allocation as $\ell\to\infty$. Our construction reproduces the sign of the multiplier in \cite{mertens2014fiscal}, not its value. Unpacking this result, we show that it comes from a tug-of-war between two unstable components that grow at the same rate and cancel out.

In a separate (but very much related) literature, the interest rate peg \textit{by itself} may exhibit some puzzling behavior. The FG puzzle literature squarely fits this description. A by-product of our analysis of the fiscal multiplier is that the equilibrium selection for inflation also removes the FG puzzle. Accordingly, we now relegate fiscal policy to the background and focus on the effects of the interest rate peg on initial inflation as the duration of the peg becomes arbitrarily large.

Building our way back up to the full model, we reintroduce inflation indexation to the model in order to study the unstable "inflation reversals" documented in \cite{carlstrom2015inflation}: with inflation indexation, the effect of a deterministic interest rate peg on initial inflation and output can switch from arbitrarily expansionary to arbitrarily contractionary for modest changes in the duration of the peg. We show that this problem is different in nature from the one documented in \cite{Ma2026clearing}. It stems from the fact that inflation follows a second order recursion inside the peg, which can give rise to complex eigenvalues: the backward induction construction rotates instead of converging. In contrast with the standard New Keynesian model considered before, we show that no inflation promise that is fixed across horizons, exit dates and inherited states can cure these oscillations. In this model, there is one jump and one state variable so we need one eigenvalue inside and one outside the unit circle inside the peg for it to be considered subcritical. Whenever the eigenvalues are complex, they are necessarily conjugates and thus have the same modulus: they can't be told apart and inflation upon exit can't select one to remove. In this case, we say that the eigenvalues are \textit{straddling the split}: in the terminology of \cite{Borcea2011parametric}, the recursion iterated by backward induction is then maxmod-nongeneric, since no single root has the largest modulus. In order to avoid this, one has to either $(i)$ choose a different calibration that doesn't give complex eigenvalues or $(ii)$ consider a model with more state variables. In option $(i)$, the model may still exhibit the forward guidance puzzle but, just as before, it can be disposed of with a suitable inflation selection upon exit. We illustrate how option $(ii)$ may work with the model featuring habits and indexation.

The model with habits and indexation has two endogenous states and one jump variable. It therefore needs two eigenvalues inside and one outside the unit circle to be considered subcritical. Crucially, two of the eigenvalues inside can be complex: this clarifies the fact that complex eigenvalues in their own right are necessary but not sufficient to get unstable oscillations. This is both necessary and sufficient in the model with indexation only. If the third eigenvalue is real, larger in modulus and inside the unit circle then the peg is supercritical (and thus subject to the FG puzzle) but a suitable inflation promise can stabilize it. If it is smaller in modulus compared to the pair of complex eigenvalues, then we are back to unstable oscillations. Under an explicit condition that rules out complex roots touching the unit circle, which fails only for very strong habits and indexation, and away from non-generic configurations, we characterize the possibilities in terms of the habit and indexation parameters, and we find that, for our calibration, the subcritical region is the most common one. Within this region, complex roots are harmless and roughly as common as real roots.

The overarching conclusion is that, if one wants to consider policy experiments with a supercritical interest rate peg, then one cannot escape the issue of equilibrium selection. In that context, the main contribution of our paper is to explicitly delimit the regions in parameter space where selecting a fixed inflation promise is either $(i)$ unnecessary, $(ii)$ needed or $(iii)$ hopeless.

\textbf{Related Literature}\textemdash Given our focus on the effects of policy at the ELB, this paper is related to \cite{eggertsson2011fiscal}, \cite{christiano2011government}, \cite{woodford2011simple}, \cite{mertens2014fiscal}, \cite{Schmidt2017fiscal}, \cite{Cochrane2017new}, \cite{wieland2018state}, \cite{Hills2018fiscal}, \cite{Miyamoto2018}, \cite{wieland2019zero}, \cite{Nakata2022expectations}, \cite{bilbiie2022neo}, \cite{Woodford2022fiscal} and \cite{Holden2023existence}. In particular, we are interested in the existence of a confidence-driven ELB episode that has been studied in \cite{Benhabib2001perils}, \cite{mertens2014fiscal}, \cite{Schmitt2017liquidity}, \cite{Armenter2018perils}, \cite{Aruoba2018}, \cite{Benigno2018stagnation}, \cite{Heathcote2018wealth}, \cite{bilbiie2022neo}, \cite{Nakata2022expectations}, \cite{Ascari2022unbearable}, \cite{ascari2023coherence}, \cite{Caramp2023bond}, \cite{Cuba2024understanding} and \cite{Murakami2026restoring}. Our analysis of reversals is closely related to \cite{carlstrom2015inflation}, to \cite{Gerke2017interest}, who show that reversals disappear when agents do not anticipate the peg, and to \cite{Gerke2020interest}, who extend this analysis to imperfect anticipation. We take anticipation as given and ask instead whether the exit promise can remove them.

To construct the solution of our model, we borrow from the methods developed in \cite{eggertsson2003optimal}, \cite{eggertsson2021toolkit} and more recently \cite{Cochrane2017new} as well as \cite{Ma2026clearing}. Because the interest rate follows an exogenous peg, we do not need to guess and verify whether the ELB binds, as in \cite{guerrieri2015occbin}, \cite{eggertsson2021toolkit} or \cite{Holden2023existence}, which allows us to obtain closed-form results even in the presence of endogenous state variables.

The rest of the paper is structured as follows. In Section \ref{sec:model}, we present the general model, the stochastic peg, and the closed-form selected promise. In Section \ref{sec:without_endo}, we study the model without habits or indexation and clarify the results of \cite{eggertsson2011fiscal} and \cite{mertens2014fiscal}. In Section \ref{sec:index_only}, we study the model with indexation only and clarify the results of \cite{carlstrom2015inflation}. In Section \ref{sec:indexation}, we study the model with both habits and indexation and show that complex roots and the failure of equilibrium selection are distinct phenomena. Section \ref{sec:conclusion} concludes.

\section{A New Keynesian model with a stochastic interest rate peg}
\label{sec:model}

\subsection{Equilibrium conditions}
\label{sec:eq_conditions}

We develop our stochastic interest rate peg in the context of a New Keynesian model with external consumption habits and price indexation. We relegate the full derivation to Section A of the Online Appendix and focus on the log-linear equilibrium conditions here:
\begin{align}
\label{eq:Euler_habit}
    \lambda_t &= \mathbb{E}_t \lambda_{t+1} - \sigma(i_t - \mathbb{E}_t \pi_{t+1}) \\
    \label{eq:habit}
    c_t &= hc_{t-1} + (1-h)\lambda_t\\
    \label{eq:NKPC_habit}
    \pi_t &= \gamma\pi_{t-1}+\kappa\left(\sigma^{-1}\lambda_t + \eta \cbar c_t+\eta(1-\cbar)g_t\right),
\end{align}
where $c_t$ denotes private consumption, $\lambda_t$ is the (negative of the) marginal utility of consumption scaled by $\sigma$, $i_t$ the nominal interest rate in deviation from its steady state, $\pi_t$ the inflation rate and $g_t$ government purchases. All variables are in log deviations from the steady state. The parameter $h\in[0,1)$ governs external habits, $\gamma\in[0,1)$ the degree of price indexation, $\eta$ is the inverse Frisch elasticity and $\cbar$ the steady-state consumption share in output. Since $y_t=n_t=\cbar c_t+(1-\cbar)g_t$, $g_t$ is the percentage deviation of government purchases from steady state. We report $dc_t/dg_t$; the response of consumption in levels to a unit increase in government purchases is $\cbar/(1-\cbar)$ times this number. We assume $\sigma,\kappa,\eta>0$ and $\cbar\in(0,1)$ throughout, so that the coefficients $\kappa_c$ and $\kappa_g$ defined below are strictly positive.

Notice that the Phillips curve \eqref{eq:NKPC_habit} isn't forward-looking. This comes from the assumption of \cite{rotemberg1982sticky}-type price adjustment costs that penalize deviations of a firm's price from the aggregate price level of the previous period, indexed to past inflation, rather than from the firm's own past price. This lagged aggregate-price benchmark is used in \cite{Bilbiie2025monetary}, to which we add indexation. An atomistic firm's current price then has no bearing on its future adjustment costs, so that inflation in excess of its indexed past value is proportional to current real marginal cost. It will be convenient to rewrite the Phillips curve as follows:
\begin{align}
\label{eq:NKPC_kappas}
\pi_t=\gamma\pi_{t-1}+\kappa_\lambda\lambda_t+\kappa_c c_t+\kappa_g g_t,\qquad \kappa_\lambda\defeq\frac{\kappa}{\sigma},\quad \kappa_c\defeq\kappa\eta\cbar,\quad\kappa_g\defeq\kappa\eta(1-\cbar),
\end{align}
where $\kbar\defeq\kappa_\lambda+\kappa_c=\kappa(\sigma^{-1}+\eta\cbar)$. The state variables are lagged consumption, when $h>0$, and lagged inflation, when $\gamma>0$. We denote their number by $n_x\in\{0,1,2\}$. Sections \ref{sec:without_endo}, \ref{sec:index_only} and \ref{sec:indexation} study the cases $h=\gamma=0$, $h=0<\gamma$ and $h,\gamma>0$, respectively. It will be convenient to work with consumption rather than marginal utility. Using \eqref{eq:habit} to substitute $\lambda_t$ out of \eqref{eq:NKPC_kappas} and \eqref{eq:Euler_habit} gives
\begin{align}
\label{eq:NKPC_c}
\pi_t&=\gamma\pi_{t-1}+\zeta_0 c_t-\zeta_1 c_{t-1}+\kappa_g g_t\\
\label{eq:Euler_c}
(1+h)c_t-hc_{t-1}&=\E_tc_{t+1}-\sigma(1-h)\left(i_t-\E_t\pi_{t+1}\right),
\end{align}
where $\zeta_0\defeq\kappa_c+\frac{\kappa_\lambda}{1-h}, \zeta_1\defeq\frac{h\kappa_\lambda}{1-h}$ and $\zeta_0-\zeta_1=\kbar$. For a given level of consumption, higher past consumption raises current marginal utility, that is, lowers $\lambda_t$, which lowers the real wage and therefore inflation. We also define $\delta_0\defeq\zeta_1/\zeta_0\in[0,h]$, with $\delta_0<h$ whenever $h>0$ because $\kappa_c>0$, and
\begin{align*}
\chi_h\defeq 1+\sigma(1-h)\zeta_0=1+\sigma\left[\kappa_\lambda+(1-h)\kappa_c\right]=1+\kappa+\sigma\kappa\eta\cbar(1-h).
\end{align*}

\subsection{The stochastic peg}

Following \cite{Cochrane2017new}, we depart from most of the literature and assume that the interest rate follows a peg. The peg considered in this paper is stochastic and nests the deterministic pegs considered in \cite{Cochrane2017new} and \cite{carlstrom2015inflation} as special cases. More specifically, the nominal interest rate $i_t$ follows an absorbing two-state Markov chain that $(i)$ starts with an interest rate at its lower bound and $(ii)$ can only stay there for a finite number of periods. Following the existing literature, we also assume that government spending is perfectly correlated with the interest rate.
\begin{definition}[Truncated Markov Chain]
\label{def:stochastic_peg}
We assume a stochastic process for $i_t$ and $g_t$ with initial values of $-\mu<0$ and $g>0$. For time periods $t,t+1,\dots,t+\ell-1$, the process follows a Markov chain with the transition matrix
\begin{align*}
\mathbf{P} = \begin{bmatrix}
p & 1 - p \\
0 & 1
\end{bmatrix}
\end{align*}
where $p\in(0,1]$ is the conditional probability to remain at the initial value. If the process is not back to its absorbing state of 0 after $\ell\geq 1$ periods, then it deterministically jumps back to its absorbing state.$\qed$
\end{definition}
The peg is imposed rather than derived from a policy rule that hits a lower bound, and our results hold for any $\mu$. This assumption departs from both \cite{eggertsson2011fiscal} and \cite{mertens2014fiscal}, in which $i_t=-\mu$ is an endogenous event that happens after either a fundamental or a sunspot shock. In practice however, given that the standard New Keynesian model features no endogenous persistence, the path of the interest rate inherits the path of the fundamental/sunspot shocks in these papers. Since they both assume an absorbing two-state Markov chain, their interest rate effectively follows the stochastic peg of Definition \ref{def:stochastic_peg} with $\ell=\infty$. Their equilibria, however, select the post-exit allocation differently, which is precisely what we study below. If $p=1$, the peg becomes deterministic, as in \cite{Werning2011managing}, \cite{Cochrane2017new} and \cite{carlstrom2015inflation}. Our objective is to understand what happens during the first period of the peg as a function of $\ell$ for a given promise of the central bank upon exit.

\subsection{Exit promises and the truncated equilibrium}

Let $\tau$ denote the (random) date at which the peg ends. Once the peg is over, the interest rate remains at its steady-state value, and the model is indeterminate. We restrict attention to post-exit continuations that are deterministic, that is, without extrinsic noise once the absorbing state has been reached, and that converge to the steady state.\footnote{Since all nonzero roots of $P$ lie inside the unit circle (Proposition \ref{prop:selection}(i)), there are also post-exit equilibria driven by extrinsic noise. The restriction is without loss of generality: the equilibrium conditions during the peg involve the post-exit allocation only through expected consumption and inflation at the exit date, and exit consumption \eqref{eq:exit_general} is linear in exit inflation. Noise after exit, or with zero mean at exit, leaves the allocation during the peg unchanged.} Following \cite{Cochrane2017new}, we select among these continuations through a promise about inflation upon exit.
\begin{definition}[Exit promise]
\label{def:exit_promise}
An exit promise is a constant $\pi^e$ such that, whenever the peg ends, inflation upon exit is $\pi_{t+\tau}=\pi^e$, irrespective of the exit date, of the state inherited from the peg and of the maximum duration $\ell$.$\qed$
\end{definition}
Invariance to $\ell$ gives content to the uniqueness results below (see Section \ref{sec:without_endo}), and invariance to the inherited state keeps the promise from altering the dynamics during the peg. As in \cite{Cochrane2017new}, the promise is a device to select among equilibria, and we do not model its implementation.
Given the promise and the inherited state, the Phillips curve \eqref{eq:NKPC_c} pins down consumption upon exit:
\begin{align}
\label{eq:exit_general}
c^e=\frac{\pi^e-\gamma\pi_{t+\tau-1}+\zeta_1c_{t+\tau-1}}{\zeta_0}.
\end{align}
Exit consumption therefore depends on the history of the peg, through the habit stock and through inherited inflation. After exit, consumption follows a linear recursion whose characteristic polynomial is $P(z)=(z-1)(z-h)(z-\gamma)+\sigma(1-h)z^2(\zeta_0z-\zeta_1)$. When its nonzero roots lie strictly inside the unit circle, which we establish in each of the following sections, any finite promise yields a continuation that converges to the steady state from any inherited state, and there is no other source of indeterminacy after exit.

During the peg, the economy exits next period with probability $1-p$, in which case consumption jumps to \eqref{eq:exit_general} evaluated at the current state. Substituting the corresponding expectations into the Euler equation \eqref{eq:Euler_c}, consumption along the peg branch satisfies (see Online Appendix, Section B.2) the following second-order linear recursion:
\begin{align}
\label{eq:peg_general}
d(p)\,\tilde c_s=p\chi_h\tilde c_{s+1}+h\tilde c_{s-1}+\vartheta\,\tilde\pi_s+(1-p)\frac{\chi_h}{\zeta_0}\pi^e+p\sigma(1-h)\kappa_gg+\sigma(1-h)\mu,
\end{align}
with $d(p)\defeq1+h+p\sigma(1-h)\zeta_1-(1-p)\delta_0$ and $\vartheta\defeq\gamma(p\chi_h-1)/\zeta_0$. In the last possible peg period, the same equation holds with $p=0$. Together with the Phillips curve, \eqref{eq:peg_general} describes the dynamics along the peg branch. The associated characteristic polynomial is given by:
\begin{align}
\label{eq:Q_general}
Q_p(z)=\left(p\chi_hz^2-d(p)z+h\right)(z-\gamma)+\gamma(p\chi_h-1)z\left(z-\delta_0\right).
\end{align}
The polynomial $Q_p$ is written for the general model with two state variables. Since $Q_p(0)=-h\gamma$, it has a root at zero for each absent state variable: when $h=0$, $\zeta_1=\delta_0=0$ and $d(p)=1$, so that $Q_p(z)=z[p\chi z^2-(1+\gamma)z+\gamma]$; when $\gamma=0$, $Q_p(z)=z[p\chi_hz^2-d(p)z+h]$; and when $h=\gamma=0$, $Q_p(z)=z^2(p\chi z-1)$. These zero roots carry no dynamics, since they come from the absent lag. In each case, the remaining factor has degree $n_x+1$, since its leading coefficient $p\chi_h$ is positive, and none of its roots is zero, since its constant term ($-h\gamma$, $\gamma$, $h$ or $-1$) is nonzero. Hence $Q_p$ has exactly $n_x+1$ nonzero roots, counted with multiplicity, which we order by modulus: $|\omega_1|\leq\dots\leq|\omega_{n_x+1}|$.

For a given horizon $\ell$, the truncated equilibrium solves a finite linear system, which can be singular at isolated horizons that we characterize below. Whenever the intermediate systems are also nonsingular, it can be computed by backward induction from the last possible peg period. With $k$ peg periods remaining at most, consumption on the peg branch is a linear function of the state, $\tilde c_s=a_k\tilde c_{s-1}+b_k\tilde\pi_{s-1}+\text{intercept}$, with $a_k=0$ when $h=0$ and $b_k=0$ when $\gamma=0$. Since the economy starts from the steady state, the impact allocation at horizon $\ell$ only depends on the intercept. Our closed-form solutions in Sections \ref{sec:index_only} and \ref{sec:indexation} only require the system at horizon $\ell$ to be nonsingular, and do not rely on this recursion. Backward induction amplifies the directions associated with roots inside the unit circle and dampens the others. When $|\omega_{n_x}|<|\omega_{n_x+1}|$, it keeps the $n_x$ smallest roots, which describe how the economy responds to its own past. When a complex pair straddles this split, no root is singled out (Sections \ref{sec:index_only} and \ref{sec:indexation}). This motivates the following definition.
\begin{definition}[Criticality of a liquidity trap]
\label{def:criticality}
The liquidity trap is subcritical if exactly $n_x$ nonzero roots of $Q_p$ lie inside the unit circle, and supercritical if all $n_x+1$ do. In a supercritical trap with $|\omega_{n_x}|<|\omega_{n_x+1}|$, $\omega_{n_x+1}$ is the excess root.$\qed$
\end{definition}
Under Assumption \ref{ass:roots} below, these two cases exhaust all $p\neq\pbar(h)$ (Proposition \ref{prop:selection}). At $p=\pbar(h)$, a root lies on the unit circle; we exclude this boundary throughout.
Definition \ref{def:criticality} generalizes the distinction between persistence below and above the threshold $\pbar$ of \cite{eggertsson2011fiscal}, \cite{bilbiie2022neo} and \cite{Ma2026clearing}, derived without endogenous state variables, to a model with up to two state variables. The next subsection gives the threshold and the selected promise in closed form. 

\subsection{The threshold and selected exit promise in closed form}

Whether a trap is subcritical or supercritical depends on how many roots of $Q_p$ lie inside the unit circle, and the number of roots inside can only change when a root crosses the circle. We rule out any contact with the unit circle away from the threshold, together with two degenerate configurations.
\begin{assumption}
\label{ass:roots}
(a) At the persistence $p\neq\pbar(h)$ under consideration, the nonzero roots of $Q_p$ are distinct and different from $\gamma$. (b) Holding the other parameters fixed, no nonzero root of $Q_p$ lies on the unit circle for any $p\in(0,1]$ other than $\pbar(h)$.
\end{assumption}
Part (a) is imposed at the persistence being studied, part (b) over the whole range of persistence, which rules out tangential contacts. With at most one state variable, part (b) always holds, and part (a) only fails on a knife-edge at which two roots coincide (see Section \ref{sec:index_only}). Since $Q_p(\gamma)=\gamma^2(p\chi_h-1)(\gamma-\delta_0)$, a root equals $\gamma$ if and only if $p=\pbar(h)$ or $\gamma=\delta_0$. With two state variables, Lemma \ref{lem:index_count} in Section \ref{sec:indexation} gives an explicit condition that is equivalent to part (b).

\begin{prop}
\label{prop:selection}
Let $h,\gamma\in[0,1)$, $\pbar(h)\defeq1/\chi_h$, and let Assumption \ref{ass:roots} hold.
\begin{enumerate}[(i)]
\item $Q_p(1)=-(1-p\chi_h)\kbar/\zeta_0$, so that $z=1$ is a root if and only if $p=\pbar(h)$, for every $\gamma$. The trap is subcritical if $p<\pbar(h)$ and supercritical if $p>\pbar(h)$. In particular, the nonzero roots of the post-exit polynomial $P=Q_1$ lie inside the unit circle.
\item Let $\pi^{e,\ast}\defeq-\mu-\kappa_gg/\chi_h$, and suppose that the trap is supercritical, which by part (i) is the case when $p>\pbar(h)$. Then, for every exit promise $\pi^e\neq\pi^{e,\ast}$ in the sense of Definition \ref{def:exit_promise}, the impact allocation $(\tilde c_t(\ell),\tilde\pi_t(\ell))$ is unbounded as $\ell\to\infty$, along the horizons at which the truncated equilibrium exists and is unique.
\end{enumerate}
\end{prop}
\begin{proof}
See Online Appendix, Section B.3.
\end{proof}
Part (i) gives an explicit expression for the threshold. Whenever $p\chi_h=1$, a peg that never ends has no well-defined rest point. Indeed, the rest point of a never-ending peg has $1-p\chi_h$ in the denominator (see Online Appendix, Section B.3), and it is not defined at the threshold. The threshold depends on habits through $\chi_h$, and is independent of the degree of indexation. As $p$ crosses $\pbar(h)$ from below, the root at $z=1$ enters the unit circle, and the trap becomes supercritical.

Part (ii) identifies the only exit promise that can keep the impact allocation finite in a supercritical trap. In the Online Appendix (Sections B.3, C.1, D.1 and E.2), we solve the truncated equilibrium exactly at every horizon. Backward induction from the last possible peg period loads on the excess root through a single term, proportional to $\pi^e-\pi^{e,\ast}$, which is amplified at least at rate $|\omega_{n_x+1}|^{-\ell}$ (faster along subsequences with a straddling pair). Every promise other than $\pi^{e,\ast}$ therefore leads to an impact allocation that diverges. We leave aside singular horizons, at which the truncated system has no solution or a continuum. The selected promise sets this term to zero. It is the promise under which exiting the peg does not change $\lambda+\sigma\pi$, the only combination of future variables that enters the Euler equation, relative to staying in the peg at its rest point. Because the Euler equation is the only forward-looking condition, this is a single linear equation in $\pi^e$, whose solution does not depend on the roots of $Q_p$. Like the threshold, the selected promise depends on habits only through $\chi_h$, and not on indexation.

Notice that Proposition \ref{prop:selection} does not say that the impact allocation converges under $\pi^{e,\ast}$, nor what it converges to. Removing the excess root is necessary for convergence, but the $n_x$ roots that backward induction keeps must also settle down. Whether they do depends on the configuration of the roots of $Q_p$, which we study in the following three sections.

With a dynamic Phillips curve, a second forward-looking condition enters, and matching expectations at the rest point generically requires two conditions with a single promise. The selected promise must then neutralize the excess root along a direction that depends on the eigenvectors of the dynamics during the peg. It therefore loses the root-independent form of part (ii), except in the model without state variables, where it depends on a root of the post-exit dynamics. We compute it numerically in Section F.2 of the Online Appendix.

The general framework that we have developed nests many existing contributions as special cases and will allow us to clarify some of the puzzling features that emerge in these models. Our first step will be to pick up where \cite{Ma2026clearing} left off. \cite{Ma2026clearing}'s main results are that, for $p>\pbar$, the equilibrium is unstable and the government spending multiplier is positive and arbitrarily large. The main message of the following section is that \cite{Ma2026clearing}'s results are a consequence of assuming (as in the existing literature) that $\pi^e=0\neq \pi^{e,\ast}$, and that assuming $\pi^e=\pi^{e,\ast}$ delivers the sign of \cite{mertens2014fiscal}'s crowding out result as a well-defined limit.

\section{Stabilizing the standard New Keynesian model at the ELB}
\label{sec:without_endo}

We first set $h=\gamma=0$, so that the model has no endogenous persistence. We then have $\lambda_t=c_t$, and the aggregate supply and demand sides are given by:
\begin{align}
\label{eq:Euler}
    c_t &= \mathbb{E}_t c_{t+1} - \sigma(i_t - \mathbb{E}_t \pi_{t+1}) \\
    \label{eq:NKPC}
    \pi_t &= \kbar c_t + \kappa_g g_t,
\end{align}
which is the familiar textbook New Keynesian model, albeit with a simpler Phillips curve. In order to understand its stability properties with the interest rate peg, it will be useful to start from the (random) period $\tau\geq 1$ where the peg at zero interest rates is over. 

\subsection{Stability after returning to the absorbing state}

Past that period, the interest rate and government spending are fixed to their steady state in levels so that $i_{t+s}=g_{t+s}=0$ for $s\geq \tau$. It is well-known since at least \cite{Kerr1996limits}, \cite{Clarida1999science} and \cite{Woodford2003interest} that a standard New Keynesian model is indeterminate and features multiple equilibria under this specification for monetary policy. Following \cite{Cochrane2017new}, we focus on stable solutions where $\lim_{s\to +\infty}\pi_{t+s}=0$. In this context, equations \eqref{eq:Euler} and \eqref{eq:NKPC} are given by:
\begin{align}
\label{eq:Euler_tau}
    c_{t+s} &= \mathbb{E}_{t+s} c_{t+s+1} + \sigma\mathbb{E}_{t+s} \pi_{t+s+1}\\
    \label{eq:NKPC_tau}
    \pi_{t+s} &= \kbar c_{t+s}.
\end{align}
It will be useful to write this as a scalar recursion for inflation. Using the Phillips curve to substitute for current and expected future consumption, equations \eqref{eq:Euler_tau}-\eqref{eq:NKPC_tau} boil down to:
\begin{align*}
    \pi_{t+s}=\left[1+\sigma\kbar\right]\mathbb{E}_{t+s}\pi_{t+s+1}.
\end{align*}
To simplify notation, let \mbox{$\chi\defeq1+\sigma\kbar>1$}. Let us take $\pi_{t+\tau}$ as given and study forward stability of the system starting from this initial condition. Under a deterministic continuation after exit, we can write $\pi_{t+s+1}=\pi_{t+s}/\chi$ for $s\geq\tau$. Since $1/\chi$ lies strictly between zero and one, deviations of inflation from its steady state shrink over time. Thus, any finite inflation allocation upon exit gives rise to a forward-stable continuation converging to zero. Consumption also converges to zero through the Phillips curve. Remember that $\pi^e\defeq\pi_{t+\tau}$ gives the inflation rate upon exit from the peg. Iterating this equation forward, we can write inflation as follows:
\begin{align}
\pi_{t+s}=\pi^e\left(\frac{1}{\chi}\right)^{s-\tau}, \qquad s\geq\tau.
\label{eq:post_solution}
\end{align}
In our setting, this condition is satisfied for any finite $\pi^e$. Using the simple Phillips curve, we immediately get $c^e\defeq c_{t+\tau}=\pi^e/\kbar$, where the superscript denotes the exit from the peg with a binding ELB constraint. Note that $c^e$ and $\pi^e$ are constant and independent from the realized exit date by construction in this world without endogenous persistence. As a result, the consumption path once the exogenous states are back to their steady state is: 
\begin{align}
c_{t+s}=\frac{\pi_{t+s}}{\kbar}=c^e\left(\frac{1}{\chi}\right)^{s-\tau}, \qquad s\geq\tau.
\end{align}
This is where the indeterminacy manifests itself: \textit{any} choice of inflation upon reaching the absorbing state is consistent with stable inflation along the transition back to the intended steady state. Note that the interest rate follows a peg throughout the experiment. As a result, the coefficient on expected future inflation, $\chi$, is the same before and after reaching the absorbing state.\footnote{This is where the assumption of an interest rate peg greatly simplifies the algebra. In a model in which the Taylor rule kicks back in upon the economy exiting the ELB constraint, the coefficient on expected future inflation changes.} Given that the recursion for inflation/consumption is stable going \textit{forward}, it is unstable going \textit{backward}. Accordingly, we focus next on how one can pick $\pi^e$ so that $\pi_t$ remains bounded as $\ell$ grows. This equilibrium is related to but distinct from the "backward-stable" equilibrium studied in \cite{Cochrane2017new}. The "backward-stable" construction is a setup in which the peg has a fixed duration but can be anticipated long before it actually materializes. In our setup, the first period is always the first period of the peg and we study what happens as its duration increases. 

\subsection{Existence of a stable impact allocation}

Let us define $\tilde{\pi}_{t}(\ell)$ as the inflation rate \textit{on impact} conditional on $i_{t}=-\mu, g_{t}=g$ for a given maximum duration of $\ell\geq 2$. Indeed, different values of $\ell$ will shape firms' and consumers' expectations before reaching the absorbing state, so we make the dependence of initial inflation and consumption on $\ell$ explicit. Using the Phillips curve \eqref{eq:NKPC} to substitute for current and expected future consumption in the Euler equation \eqref{eq:Euler} and using the fact that $i_s=-\mu$, inflation in any period $s$ of the peg satisfies
\begin{align*}
    \pi_s=\chi\mathbb{E}_s\pi_{s+1}+\kappa_g\left(g_s-\mathbb{E}_sg_{s+1}\right)+(\chi-1)\mu.
\end{align*}
In order to understand how to compute the equilibrium at the ELB, it is useful to consider what happens if the ELB is still binding at time period $t+\ell-1$, the last period of the peg. In this context, given that the maximum of $\ell$ periods has been reached, exit from the ELB next period is a certain event. In that case, $\mathbb{E}_{t+\ell-1}\pi_{t+\ell}=\pi^e$ and $\mathbb{E}_{t+\ell-1}g_{t+\ell}=0$. This in turn implies that the inflation rate at time $t+\ell-1$ is:
\begin{equation}
    \tilde\pi_{t+\ell-1}=\chi\pi^e+\kappa_gg+(\chi-1)\mu.
    \label{eq:last_peg}
\end{equation}
Government spending enters this expression directly through the Phillips curve. Since the peg has reached its maximum duration, consumption and inflation next period are fixed by the chosen exit allocation. For a given exit inflation rate, higher government spending in this final period raises current inflation but leaves current consumption unchanged. Note that, once one has picked $\pi^e$ and a value for government spending, $\tilde\pi_{t+\ell-1}$ is fully determined. Now consider what happens if the ELB is still a relevant constraint at time $t+\ell-2$. Expected government spending next period is $pg$, and the equilibrium inflation rate is given by
\begin{align*}
    \tilde\pi_{t+\ell-2}&=p\chi\tilde\pi_{t+\ell-1}+(1-p)\chi\pi^e+(1-p)\kappa_gg+(\chi-1)\mu \\
    &=\left[p\chi^2+(1-p)\chi\right]\pi^e+\left[1+p(\chi-1)\right]\kappa_gg+(1+p\chi)(\chi-1)\mu.
\end{align*}
Note that the interest rate and government spending being away from their steady states influence $\tilde\pi_{t+\ell-2}$ both directly (the terms $(\chi-1)\mu$ and $\kappa_gg$) and through expectations (the terms $p\chi(\chi-1)\mu$ and $p(\chi-1)\kappa_gg$). Further, there is a possibility that, from the perspective of period $t+\ell-2$, the economy randomly exits the ELB next period. In that case, the inflation rate will be given by $\pi^e$ and this gets a weight of $1-p$ given that this is the probability that the peg at the ELB ends. Finally, agents in the model know that the peg at the ELB will end \textit{for sure} in two periods. This explains the term $(p\chi)\cdot(1\times\chi)=p\chi^2$ where the $1$ comes from the certain exit. Nothing is special about time period $t+\ell-2$ and one can work backwards all the way to time period $t$, which gives:
\begin{align*}
    \tilde\pi_t(\ell)\!=\!\left[\sum_{j=0}^{\ell-1}(p\chi)^j\right](\chi-1)\mu+\left[(1-p)\sum_{j=0}^{\ell-2}(p\chi)^j+(p\chi)^{\ell-1}\right]\left[\chi\pi^e+\kappa_gg\right].
\end{align*}
This expression shows how inflation on impact depends on the interest rate peg, government spending during the peg, and inflation upon exit. The coefficients in this expression depend on $\ell$ through powers of $p\chi$ and the associated geometric sums. These sums converge as $\ell$ grows when $p\chi<1$ and diverge when $p\chi> 1$. This fact motivates the following corollary:

\begin{corollary}
\label{cor:pbar}
Let $\pbar=\pbar(0)$, the critical persistence level $\pbar(h)$ from Proposition \ref{prop:selection} evaluated at $h=0$. It follows that     
\begin{equation*}
    \pbar\defeq\frac{1}{\chi}=\frac{1}{1+\sigma\kbar}=\frac{1}{1+\kappa(1+\sigma\eta\cbar)}.
\end{equation*}
In addition, $\chi=\chi_0$, the composite parameter $\chi_h$ from subsection \ref{sec:eq_conditions}, evaluated at $h=0$. Therefore, our standard New Keynesian model is in a subcritical liquidity trap if $p<\pbar$ and in a supercritical liquidity trap if $p>\pbar$.
\end{corollary}
\begin{proof}
At $h=0$, $\zeta_0=\kbar$ and $\chi_0=1+\sigma\kbar=\chi$. The result is then Proposition \ref{prop:selection}(i), whose Assumption \ref{ass:roots} holds trivially since the only nonzero root of $Q_p$ is $1/(p\chi)$.
\end{proof}

This result allows us to study the properties of $\tilde\pi_t(\ell)$ as a function of $\ell$ explicitly. This is described in the following proposition.

\begin{prop}
\label{prop:finite_limit}
Take a maximum duration of $\ell\geq 2$ and a finite exit promise $\pi^e$ in the sense of Definition \ref{def:exit_promise}. Then the on-impact inflation rate can be written as:
\begin{align*}
    \tilde\pi_t(\ell)=\chi\pi^e+\kappa_gg+(\chi-1)\mu+\left[\sum_{j=0}^{\ell-2}(p\chi)^j\right]p(\chi-1)\left[\chi\pi^e+\kappa_gg+\chi\mu\right].
\end{align*}
We need to differentiate two cases. \textbf{(i)} If $p<\pbar$, then we have
\begin{align*}
    \lim_{\ell\to\infty}\tilde\pi_t(\ell)&=\frac{(1-p)\chi\pi^e+(1-p)\kappa_gg+(\chi-1)\mu}{1-p\chi}, \\
    \lim_{\ell\to\infty}\tilde c_t(\ell)&=\frac{(1-p)\chi\pi^e+p(\chi-1)\kappa_gg+(\chi-1)\mu}{\kbar(1-p\chi)},
\end{align*}
which corresponds to (a simplified version of) the allocation described in \cite{eggertsson2011fiscal} if $\pi^e=0$.\\ 
\textbf{(ii)} If $p> \pbar$, then $\tilde\pi_t(\ell)$ converges to a finite limit as $\ell\to\infty$ if and only if
\begin{align*}
    \pi^e=\pi^{e,\ast}\defeq -\mu-\frac{\kappa_g}{\chi}g.
\end{align*}
\end{prop}
\begin{proof}
See Online Appendix, Section C.1.
\end{proof}
The first take-away from Proposition \ref{prop:finite_limit} is that, if the economy is in a subcritical liquidity trap, then the allocation on impact converges to a finite limit as $\ell$ grows arbitrarily large because $p\chi<1$. This mimics the experiment considered in \cite{eggertsson2011fiscal} in which, in the absence of shocks once the economy escapes the ELB, inflation immediately returns to its (absorbing) steady state that features $\pi_{t+s}=0$ for $s\geq\tau$. 

The second take-away from Proposition \ref{prop:finite_limit} is that, if the economy is in a supercritical liquidity trap then there is only one inflation value upon exit that guarantees a stable impact allocation as $\ell$ grows arbitrarily large. If one considers an experiment with an active Taylor rule upon exit from the ELB (such that $\pi^e=0$), then both $\tilde c_t(\ell)$ and $\tilde\pi_t(\ell)$ blow up as $\ell$ grows arbitrarily large\textemdash this is the main result in \cite{Ma2026clearing}. Note that $\pi^{e,\ast}$ is strictly negative for any non-negative $g$.\footnote{At the boundary $p=\pbar$, the geometric sum in Proposition \ref{prop:finite_limit} equals $\ell-1$, so that impact inflation diverges linearly for every $\pi^e\neq\pi^{e,\ast}$ and equals $-\mu$ under $\pi^{e,\ast}$. The same promise is therefore necessary and sufficient for convergence at the boundary (Online Appendix, Section C.1).}

The uniqueness of $\pi^{e,\ast}$ relies on the promise being independent of $\ell$: since $\tilde\pi_t(\ell)=-\mu+C_\ell\left(\pi^e-\pi^{e,\ast}\right)$, with $C_\ell$ growing like $(p\chi)^\ell$ (see Online Appendix, Section C.1), the promise $\pi^{e,\ast}+x/C_\ell$ converges to $\pi^{e,\ast}$ while holding impact inflation at $-\mu+x$. Definition \ref{def:exit_promise} rules out such promises.

\begin{figure}[htbp]
    \centering
    \captionsetup{position=bottom}
    \begin{subfigure}[t]{0.49\textwidth}
        \centering
        \extfig[width=\linewidth]{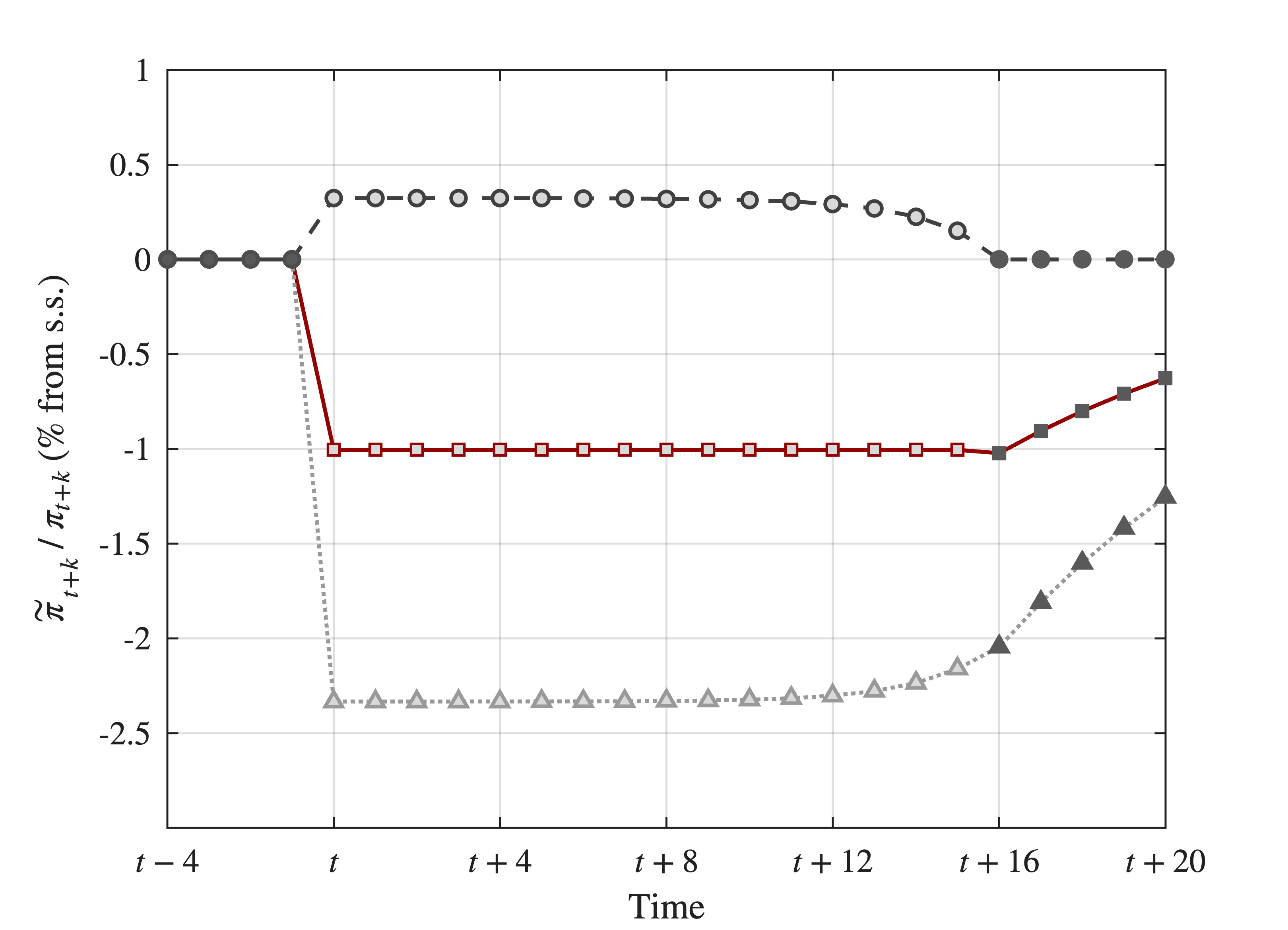}
        \caption{$p=0.5$}
        \label{fig:inflation_paths_mild}
    \end{subfigure}\hfill
    \begin{subfigure}[t]{0.49\textwidth}
        \centering
        \extfig[width=\linewidth]{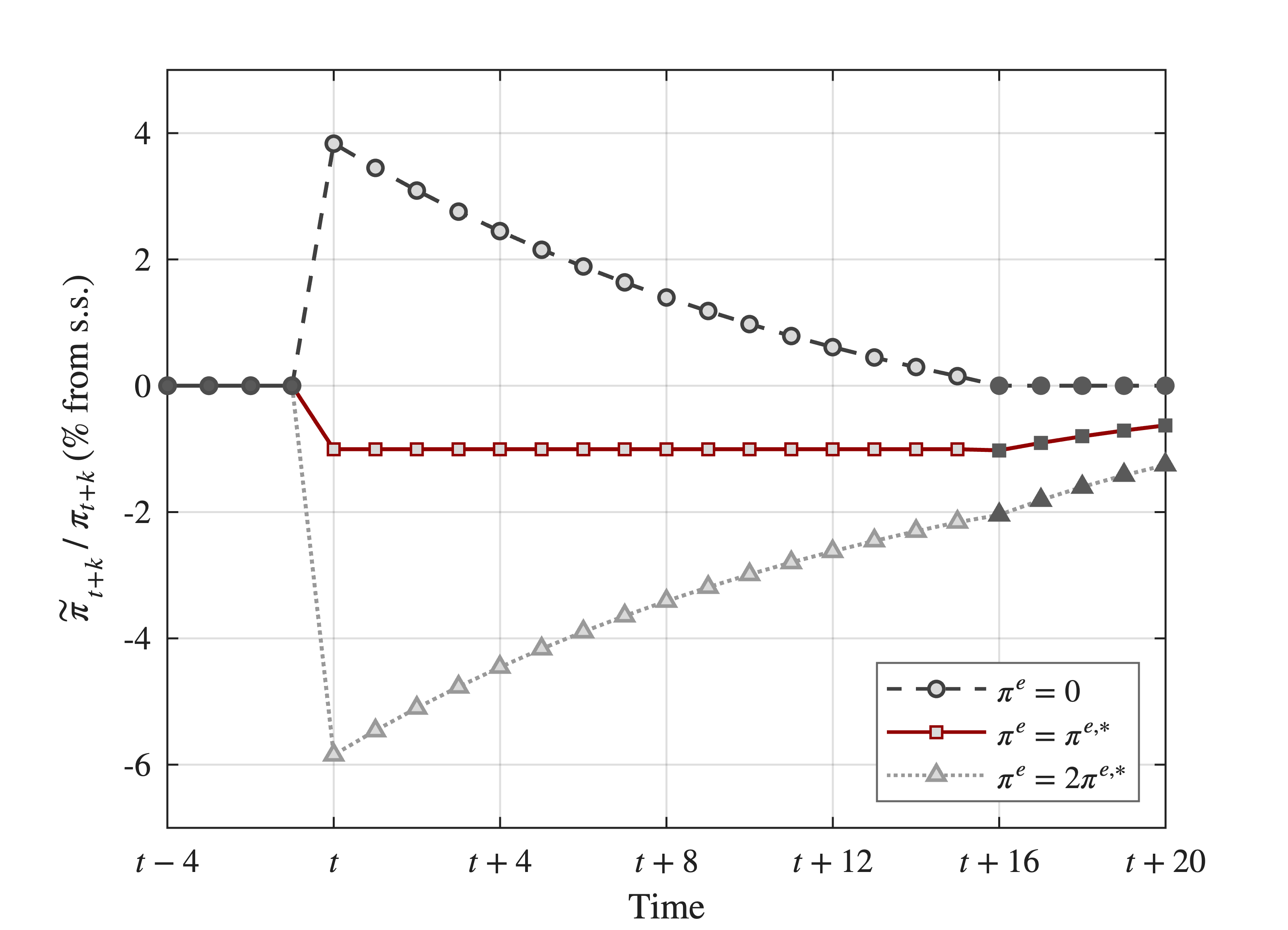}
        \caption{$p=0.95$}
        \label{fig:inflation_paths_high}
    \end{subfigure}

    \caption{Inflation paths for different exit promises}
    \label{fig:inflation_paths}
\end{figure}

The third take-away from Proposition \ref{prop:finite_limit} is that it gives a \textit{family} of solutions for $\tilde\pi_t(\ell)$ indexed by inflation upon exit. We provide a visualization of this fact in Figure \ref{fig:inflation_paths}, where we distinguish the two cases of subcritical/supercritical liquidity traps.\footnote{The calibration is given by $\sigma=1$, $\kappa=0.05$, $\eta=2$, and $\cbar=0.8$, so that $\pbar=1/\chi=0.885$. The size of the peg and of government spending are $\mu=0.01005$ and $g=0.01$.} In both cases, we consider a draw where the economy stays at the ELB for a maximum duration of $\ell=16$. We then plot inflation paths for different values of exit inflation, from four quarters before the peg starts to four quarters after it ends. Light-filled markers trace inflation conditional on the peg remaining in place. Before the final peg period, the economy continues along this path with probability $p$ or exits to the chosen $\pi^e$ with probability $1-p$. Dark-filled markers show the assumed pre-peg steady state and the deterministic continuation following exit at $t+\ell$. An earlier exit would start the same continuation sooner.

Notice that, for the subcritical trap in the left panel, the inflation paths become progressively flatter as we move backward from the exit date. Depending on the chosen exit inflation rate, inflation may rise or fall, but each path approaches its own finite level. This is because the backward induction mapping is a \textit{contraction} whenever $p<\pbar$. In the right panel, by contrast, the mapping is an \textit{expansion}, so the paths become progressively steeper as we move backward, except for the selected path, which remains constant during the peg. This is the reason why the right panel is similar qualitatively to the one reported in \cite{Cochrane2017new}. As a result, the interest rate peg doesn't have to imply an explosive path going backwards. It only does so if it is \textit{expected} to be persistent enough. In this context, the deterministic peg considered in \cite{Cochrane2017new} is supercritical and maximally persistent under his maintained assumption of $p=1$.

Now that we have established the conditions under which a stable impact allocation exists, we move our focus to studying the qualitative properties of this allocation and in particular how it depends on government spending. In line with the literature, we begin with the case of a subcritical liquidity trap.

\subsection{Fiscal policy in a subcritical liquidity trap}

Given the results from proposition \ref{prop:finite_limit} for subcritical liquidity traps, we assume that $\pi^e$ is left unrestricted, and that it does not respond to government spending. This will nest the usual setup in the literature in which $\pi^e=0$. We show in the following proposition that our construction delivers a result consistent with those in \cite{eggertsson2011fiscal} as well as \cite{christiano2011government} and \cite{woodford2011simple} in the limit as $\ell\to +\infty$.

\begin{prop}
Assume that $\pi^e$ is given and does not respond to $g$, and that $p<\pbar$. Then the government spending multiplier is such that
\begin{align}
\nonumber
\lim_{\ell\to +\infty}m_g^c(\ell) &= \frac{\sigma p\kappa_g}{(1-p)-\sigma p\kbar}=\frac{\sigma p\kappa\eta(1-\cbar)}{(1-p)-p\kappa(1+\sigma\eta\cbar)}>0,
\end{align}
which is a special case of the result derived in \cite{eggertsson2011fiscal}.     
\end{prop}
\begin{proof}
See Online Appendix, Section C.2.
\end{proof}
Given that inflation upon exit doesn't adjust to the increase in government spending during the trap, it vanishes from the equilibrium outcome as we take the partial derivative with respect to $g$. This is consistent with the results derived in \cite{Ma2026clearing}. Loosely speaking, even if there is an inflation promise in the background, as long as it is not tied to government spending the same multiplier obtains as if a standard Taylor rule kicks back in upon exit from the trap. As can be expected, matters will be more delicate as soon as we assume that $p> \pbar$. Accordingly, we turn to this issue next.

\subsection{Fiscal policy in a supercritical liquidity trap}

Given the result from proposition \ref{prop:finite_limit} that exit inflation is crucial whenever $p>\pbar$, we assume that the exit inflation rate is such that $\pi^e=\pi^{e,\ast}$ to guarantee a stable allocation in the short run. We describe the values of consumption and inflation at the onset of the interest rate peg at the ELB in the following proposition. 

\begin{prop}
Assume that $\pi^e=\pi^{e,\ast}$. Then, for every $\ell\geq1$ and every $p\in(0,1]$, we have:
\begin{align}
\label{eq:ctell_supercritical}
    \tilde c_t(\ell)&=-\frac{\mu+\kappa_gg}{\kbar}, \\
    \tilde\pi_t(\ell)&=-\mu.
\end{align}
\end{prop}
\begin{proof}
See Online Appendix, Section C.3.
\end{proof}
These are the expressions that we will use to compute the impact effect of an emergency increase in government spending at the onset of the interest rate peg. Importantly, note that $g$ directly affects the during-peg allocation and also enters the selected exit inflation rate $\pi^{e,*}$. If one changes $g$ without changing $\pi^{e}$, then the exit inflation rate is not consistent with stable inflation on impact in the limit as $\ell\to +\infty$ in a supercritical liquidity trap. By assuming that $\pi^{e}=\pi^{e,\ast}$, we ensure that changing $g$ endogenously leads to a change in the exit inflation rate whenever $p>\pbar$. Among exit promises in the sense of Definition \ref{def:exit_promise}, this is the only way in this model to keep the allocation itself finite above the threshold as the truncation horizon increases and the interest rate converges to the Markov chain postulated in \cite{mertens2014fiscal}. A finite multiplier only requires the slope $d\pi^e/dg=-\kappa_g/\chi$: a constant shift of the promise leaves the multiplier unchanged, even though it makes the allocation diverge. Before moving on to describing the government spending multiplier, we derive an intermediate result about the sensitivity of exit inflation with respect to higher government spending during the liquidity trap.

\begin{prop}
\label{prop:dpistar_dg}
Assume that $\pi^{e}=\pi^{e,*}$ so that is adjusts endogenously with $g$. It follows that
\begin{equation*}
    \frac{d\pi^{e}}{dg}=-\frac{\kappa_g}{\chi}=-\frac{\kappa\eta(1-\cbar)}{1+\kappa(1+\sigma\eta\cbar)}<0.
\end{equation*}
\end{prop}
\begin{proof}
See Online Appendix, Section C.4.
\end{proof}

Proposition \ref{prop:dpistar_dg} guarantees that higher government spending during the liquidity trap requires lower inflation once the trap is over. Indeed, holding exit inflation fixed, higher government spending is inflationary during the trap, as shown in an environment where $\pi^{e}=0$ in \cite{Ma2026clearing}. This, in isolation, sets inflation off the stable path and requires anticipated lower inflation upon exit to go back on the stable path. The Phillips curve guarantees that this also translates into a decrease in consumption upon exit. 

Let $m^c_g(\ell)$ denote the impact consumption multiplier of an increase in government spending for a given value of $\ell$. It can be readily computed using equation \eqref{eq:ctell_supercritical}. It will be instructive however to inspect its building blocks. Given our current assumptions, the impact effect on consumption will be the sum of two components. The first one is due to the effects of higher government spending in a liquidity trap for a given exit inflation rate. The second will pick up the effects of the required adjustments of consumption/inflation upon exit. These are described formally in the following proposition.

\begin{prop}
\label{prop:dc_dg}
Assume that $p>\pbar$ and that $\pi^{e}=\pi^{e,*}$. The impact government spending multiplier on consumption in a liquidity trap is given by:
\begin{equation}
    m_g^c(\ell)
        =\underbracket{\left.\frac{\partial\tilde c_t(\ell)}{\partial g}\right|_{\pi^e}}_{\text{liquidity trap channel}}
        + \quad \underbracket{\left.\frac{\partial\tilde c_t(\ell)}{\partial\pi^e}\right|_g\frac{d\pi^{e,*}}{dg}}_{\text{expected exit channel}}.
    \label{eq:multiplier_channels}
\end{equation}
The impact multiplier can be further decomposed as follows:
\begin{align}
\nonumber
    m_g^c(\ell)
    ={}&\left[\sum_{i=0}^{\ell-2}(p\chi)^i\right]p\sigma\kappa_g -\frac{\kappa_g}{\kbar}
    -\left[\sum_{i=0}^{\ell-2}(p\chi)^i\right]p\sigma\kappa_g \\
    ={}&-\frac{\kappa_g}{\kbar}=-\frac{\eta(1-\cbar)}{\sigma^{-1}+\eta\cbar}<0.
\label{eq:mcgl_compensated}
\end{align}
The multiplier is then independent of $\ell$ for every $\ell\geq1$, with the sum understood to be zero when $\ell=1$. 
\end{prop}
\begin{proof}
See Online Appendix, Section C.5.
\end{proof}
The main result of Proposition \ref{prop:dc_dg} has three parts. First, the possibility that $p>\pbar$ implies that the backward propagation factor $p\chi$ is strictly larger than 1. This in turn means that both the liquidity trap and the expected exit channels in equation \eqref{eq:multiplier_channels} diverge away as $\ell\to +\infty$. Second, choosing $\pi^{e}$ to adjust endogenously with $g$ ensures that those two diverging sums exactly cancel out for every value of $\ell$ even if $p>\pbar$, leaving only a finite remainder. Third, in our backward-looking Phillips curve setting, the government spending multiplier is strictly negative and independent of $\ell$, because the impact allocation under $\pi^{e,\ast}$ given in equation \eqref{eq:ctell_supercritical} does not depend on $\ell$.\footnote{With a standard dynamic Phillips curve, the growing terms still cancel, but a decaying component remains and the multiplier converges to a negative limit \textemdash see Online Appendix, Section F.1.}

The bottom line of Proposition \ref{prop:dc_dg} is that, in this tug-of-war between the liquidity trap and expected exit inflation channels, the second gets the last word. Given that lower expected inflation upon exit is contractionary for the period before that under a fixed interest rate, this effect percolates back to the first period. This explains the negative multiplier obtained in equation \eqref{eq:mcgl_compensated}. According to this explanation, the liquidity trap channel is still expansionary even if $p>\pbar$ (in fact even more so) and the crowding out effect isn't due to new mechanisms that materialize whenever $p$ crosses some critical threshold. It is instead due to standard expectations of contractionary policy upon exit from the peg. The promise explains why impact inflation does not respond to spending, but the size of the crowding out is the flexible-price benchmark: with impact inflation pinned at $-\mu$, the Phillips curve fixes real marginal cost, and $-\kappa_g/\kbar$ is the flexible-price response of consumption to spending in this model.

In fact, the algebra behind Propositions \ref{prop:dpistar_dg} and \ref{prop:dc_dg} never uses $p>\pbar$. Table \ref{tab:two_rules} shows that the sign of the multiplier in the standard New Keynesian model is a property of the exit rule, while persistence determines which rules deliver a finite limit. The comparison between \cite{eggertsson2011fiscal} and \cite{mertens2014fiscal} is therefore a comparison between two policy experiments.

\begin{table}[htbp]
\centering
\caption{Limiting consumption multiplier $\lim_{\ell\to\infty}d\tilde c_t(\ell)/dg$ under two exit rules}
\label{tab:two_rules}
\begin{tabular}{lcc}
\toprule
 & Subcritical ($p<\pbar$) & Supercritical ($p>\pbar$)\\
\midrule
Fixed promise, $d\pi^e/dg=0$ & $\dfrac{p\sigma\kappa_g}{1-p\chi}>0$ & no finite limit\\[10pt]
Selected promise, $\pi^e=\pi^{e,\ast}(g)$ & $-\dfrac{\kappa_g}{\kbar}<0$ & $-\dfrac{\kappa_g}{\kbar}<0$\\
\bottomrule
\end{tabular}
\end{table}

Note that equation \eqref{eq:mcgl_compensated} does \textit{not} boil down to the expression derived in \cite{mertens2014fiscal}. Our negative multiplier comes from the slope $d\pi^{e,\ast}/dg$ of the promise, not from its level. That being said, we have shown in \cite{Ma2026clearing} that the negative consumption multiplier in \cite{mertens2014fiscal} cannot be obtained as the limit of truncated economies in which inflation returns to zero upon exit, at random and forced exits alike, and is instead an analytical continuation used outside of its radius of convergence. The construction in the present paper shows instead that a negative effect of public consumption on private consumption can be obtained as the limit of a converging sequence, provided the exit promise moves with spending. It rests, however, on magnitudes that grow without bound and cancel exactly, so that a small misspecification of the promise has effects that grow like $(p\chi)^\ell$.

All the results presented so far pertain to (a simplified version of) the textbook New Keynesian model without endogenous propagation mechanisms. A natural question is whether they extend to models with endogenous state variables, which are known to potentially generate reversals under interest rate pegs as shown in \citep{carlstrom2015inflation}. In order to tackle that question, we now turn to the model with price indexation. The literature on the FG puzzle and reversals focuses exclusively on monetary policy. Accordingly, we adopt the same focus and assume that government spending is constant in the remainder of this paper.   

\section{Can monetary policy stabilize the reversals?}
\label{sec:index_only}

We now set $h=0$ and $\gamma\in(0,1)$. The only state variable is lagged inflation, and the model is a simplified version of the model with inflation indexation in \cite{carlstrom2015inflation}. Since $\lambda_t=c_t$, the Phillips curve gives $c_t=(\pi_t-\gamma\pi_{t-1}-\kappa_gg_t)/\kbar$. Substituting into the Euler equation and writing $\chi\defeq1+\sigma\kbar$ as in Section \ref{sec:without_endo}, inflation satisfies
\begin{align}
\label{eq:infl_index}
(1+\gamma)\pi_t=\gamma\pi_{t-1}+\chi\E_t\pi_{t+1}+\kappa_g\left(g_t-\E_tg_{t+1}\right)-(\chi-1)i_t.
\end{align}
After exit, the characteristic polynomial of \eqref{eq:infl_index} is $\chi z^2-(1+\gamma)z+\gamma$. It is positive at $z=0,1$ and being convex, attains its minimum at $(1+\gamma)/(2\chi)\in (0,1)$, so that real roots lie in $(0,1)$, while complex roots have modulus $\sqrt{\gamma/\chi}<1$: as in the standard New Keynesian model of Section \ref{sec:without_endo}, any finite promise gives a bounded continuation. During the peg, using the fact that $\E_s\pi_{s+1}=p\tilde\pi_{s+1}+(1-p)\pi^e$ and $\E_sg_{s+1}=pg$, we can write
\begin{align}
\label{eq:peg_infl}
(1+\gamma)\tilde\pi_s=\gamma\tilde\pi_{s-1}+p\chi\tilde\pi_{s+1}+(1-p)\chi\pi^e+(1-p)\kappa_gg+(\chi-1)\mu.
\end{align}
The same equation holds with $p=0$ in the last possible peg period, and with $\tilde\pi_{s-1}=0$ at the onset of the peg.

\subsection{Backward induction with lagged inflation}

Working backward from the last possible peg period, inflation along the peg branch necessarily features last period's inflation on the right hand side and can be written as follows:
\begin{align}
\label{eq:pi_lmk_index}
\tilde{\pi}_{t+\ell-k} = \delta_k\tilde{\pi}_{t+\ell-k-1} + \alpha_k\left(\pi^e-\pi^{e,\ast}\right)+(\delta_k-1)\mu,
\end{align}
where $\pi^{e,\ast}=-\mu-\kappa_gg/\chi$ is the selected promise of Proposition \ref{prop:selection}, and the coefficients $\delta_k$ and $\alpha_k$ depend only on the structural parameters, on $p$ and on $k$. If the peg were to last forever, the limit of the coefficient $\delta_k$ on lagged inflation (if it exists) would be the slope of the policy rule that one obtains with a standard state-space solution. It is therefore crucial to understand whether the sequence $\left\{\delta_k\right\}_{k\geq 1}$ converges to a well-defined limit or not. Since the backward recursion divides at each step, it breaks down whenever a denominator vanishes, even if the truncated equilibrium exists. We therefore state the result in terms of two linear recursions:

\begin{prop}
\label{prop:index_recursion}
Define the sequences $\{u_\ell\}_{\ell\geq-1}$ and $\{v_\ell\}_{\ell\geq0}$ by $u_{-1}=0$, $u_0=1$, $v_0=1$ and, for $\ell\geq1$,
\begin{align}
\label{eq:AR2_u_ell}
u_{\ell} &= (1+\gamma)u_{\ell-1} - p\chi\gamma u_{\ell-2},\\
v_\ell&=p\chi v_{\ell-1}+(1-p)\chi u_{\ell-1}.
\label{eq:v_ell}
\end{align}
Suppose that the peg lasts for a maximum of $\ell\geq 1$ periods. The determinant of the linear system that defines the truncated equilibrium is $u_\ell$, so that the truncated equilibrium exists and is unique if and only if $u_\ell\neq0$. In that case, the impact effect on inflation and consumption is given by
\begin{align}
\label{eq:pil_index}
\tilde{\pi}_t(\ell) &= \frac{v_\ell}{u_\ell}\left(\pi^e-\pi^{e,\ast}\right)+\left(\frac{\gamma u_{\ell-1}}{u_\ell}-1\right)\mu,\qquad \tilde c_t(\ell)=\frac{\tilde\pi_t(\ell)-\kappa_gg}{\kbar},
\end{align}
If, in addition, $u_k\neq0$ for every $k\leq\ell$, then the coefficients in \eqref{eq:pi_lmk_index} are $\delta_k=\gamma u_{k-1}/u_k$ and $\alpha_k=v_k/u_k$, and $\delta_k$ follows the backward recursion
\begin{align}
\delta_k& = \frac{\gamma}{1+\gamma-p\chi\delta_{k-1}}\defeq F(\delta_{k-1}),\qquad\delta_0=0.
\label{eq:delta_index}
\end{align}
\end{prop}
\begin{proof}
See Online Appendix, Section D.1. Written in terms of inflation along the peg branch, the system \eqref{eq:peg_infl} is tridiagonal, and its determinant is a continuant that satisfies \eqref{eq:AR2_u_ell}. Equation \eqref{eq:pil_index} then follows from Cramer's rule.
\end{proof}
The initial condition $\delta_0=0$ reflects the fact that exit inflation does not depend on the inherited state. Equation \eqref{eq:pil_index} shows that this depends on two ratios: $\delta_\ell=\gamma u_{\ell-1}/u_\ell$, which does not depend on the promise, and $v_\ell/u_\ell$, which multiplies the distance between the promise and $\pi^{e,\ast}$. Mathematically, $F$ is a Riccati-type difference equation and \eqref{eq:AR2_u_ell} is its standard linearization \citep{Elaydi2005introduction}. The characteristic equation $r^2-(1+\gamma)r+p\chi\gamma=0$ has discriminant $\Delta = (1+\gamma)^2-4p\chi\gamma$ and roots $r_1,r_2$ with $|r_1|\geq|r_2|$. The nonzero roots of $Q_p$ in \eqref{eq:Q_general} are $\gamma/r_1$ and $\gamma/r_2$. When $|r_1|>|r_2|$, $\gamma/r_1$ is kept by backward induction and $\gamma/r_2$ is the excess root in a supercritical trap. When $r_1$ and $r_2$ are complex conjugates, neither root is singled out. We differentiate two cases, depending on the sign of $\Delta$.\footnote{When $\Delta=0$, $r_1=r_2=(1+\gamma)/2$ and $u_\ell=(1+\ell)r_1^\ell$, so that $\delta_\ell\to\gamma/r_1$ at rate $1/\ell$. Since $\Delta=0$ implies $p\chi=(1+\gamma)^2/(4\gamma)>1$, the trap is supercritical, and impact inflation converges if and only if $\pi^e=\pi^{e,\ast}$, exactly as in Proposition \ref{prop:index_real} (Online Appendix, Section D.2).}

\begin{prop}
\label{prop:index_real}
Assume that $\Delta>0$, and let $\pbar=1/\chi$ as in Corollary \ref{cor:pbar}. Then $u_\ell>0$ for every $\ell$, so that the truncated equilibrium exists at every horizon. If $p<\pbar$, then both $\delta_\ell$ and $v_\ell/u_\ell$ converge to finite limits, and for every exit promise
\begin{align*}
\lim_{\ell\to\infty}\tilde{\pi}_t(\ell) = \frac{(1-p)\chi}{r_1-p\chi}\left[\pi^e+\mu+\frac{\kappa_g}{\chi}g\right]+\left(\frac{\gamma}{r_1}-1\right)\mu,
\end{align*}
where $r_1 = (1+\gamma+\sqrt{\Delta})/2$. If $p>\pbar$, then, among exit promises in the sense of Definition \ref{def:exit_promise}, $\tilde{\pi}_t(\ell)$ has a finite limit if and only if $\pi^e=\pi^{e,\ast}$, in which case $\tilde\pi_t(\ell)=(\delta_\ell-1)\mu$ for every $\ell$ and
\begin{align*}
\lim_{\ell\to\infty}\tilde{\pi}_t(\ell) = \left(\frac{\gamma}{r_1}-1\right)\mu.
\end{align*}
\end{prop}
\begin{proof}
See Online Appendix, Section D.2.
\end{proof}
Notice first that indexation does not move the threshold: it is the same as in the model without endogenous state variables from Section \ref{sec:without_endo}. The threshold is the persistence at which a peg that never ends has no well-defined rest point. Exiting the peg changes current variables but not lagged ones, so lagged inflation enters the Phillips curve in the same way whether the peg continues or ends, and indexation drops out. Habits drop out through lagged consumption for the same reason, but they also dampen the response of current consumption to the jump in marginal utility upon exit, since $c_t-hc_{t-1}=(1-h)\lambda_t$. This is why the threshold depends on habits through $\chi_h$ (Section \ref{sec:indexation}). 

\begin{figure}[!htbp]
\centering
\caption{Cobweb dynamics with real roots}
\extfig[width=0.9\textwidth]{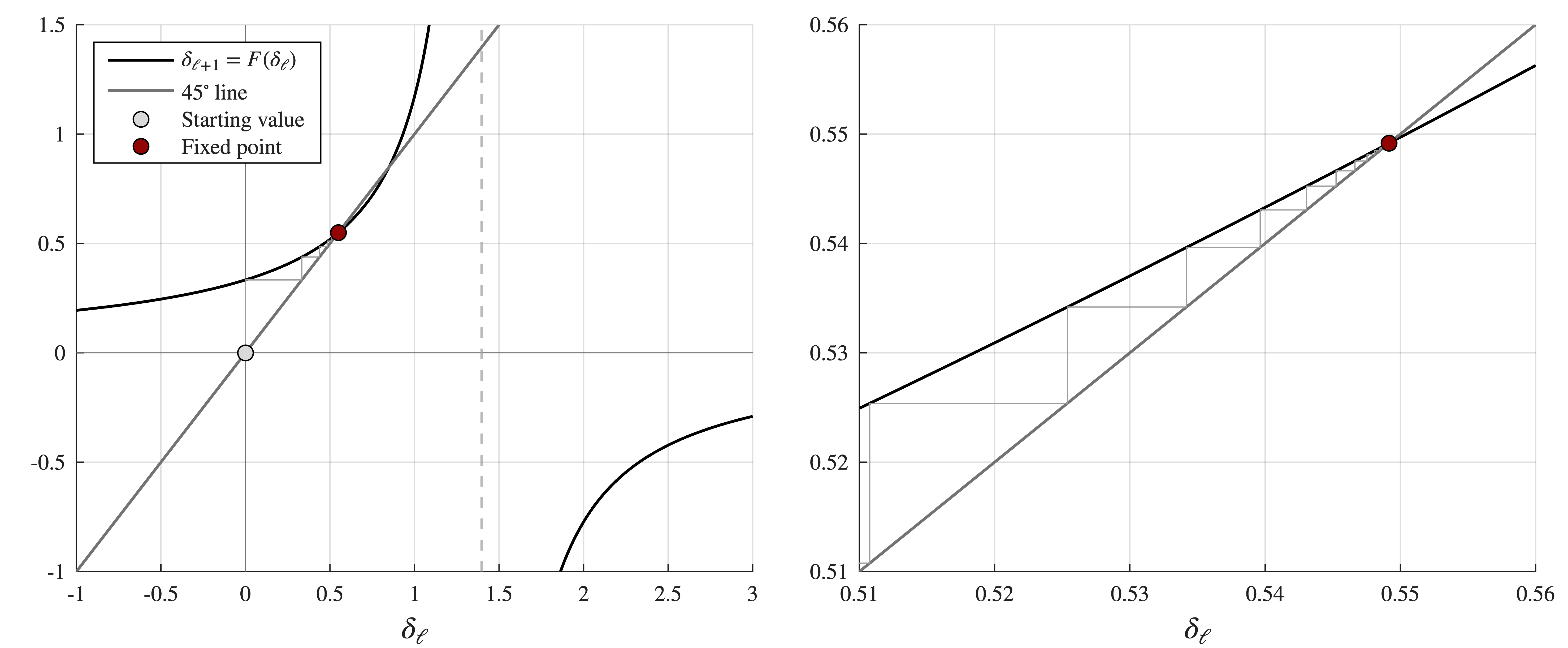}
\begin{minipage}{0.9\textwidth}
\protect\footnotesize Notes: $\gamma=0.5$, $p=0.95>\pbar=0.885$, so that $\Delta>0$ and the trap is supercritical. In the left panel, the gray dot marks the starting value $\delta_0=0$, and the dashed line marks the vertical asymptote of $F$ at $\delta=(1+\gamma)/(p\chi)$. Remaining calibration as in Figure \ref{fig:inflation_paths}.
\end{minipage}
\label{fig:cobweb_real}
\end{figure}

If $p$ is below the threshold, the limit exists for every exit inflation rate, although its level depends on the promise. If $p$ is above it, working backward from the terminal condition amplifies the component along the excess root. When the roots are real, this is an expansion along a single direction, and the impact effect is finite if and only if exit inflation takes the selected value. When the roots are complex, the kept and excess roots have the same modulus, the backward mapping combines an expansion with a rotation, and no fixed exit promise delivers a finite limit. We first illustrate the case where $\delta_\ell$ converges in Figure \ref{fig:cobweb_real}.

\begin{figure}[!htbp]
\centering
\caption{Cobweb dynamics with complex roots}
\extfig[width=0.9\textwidth]{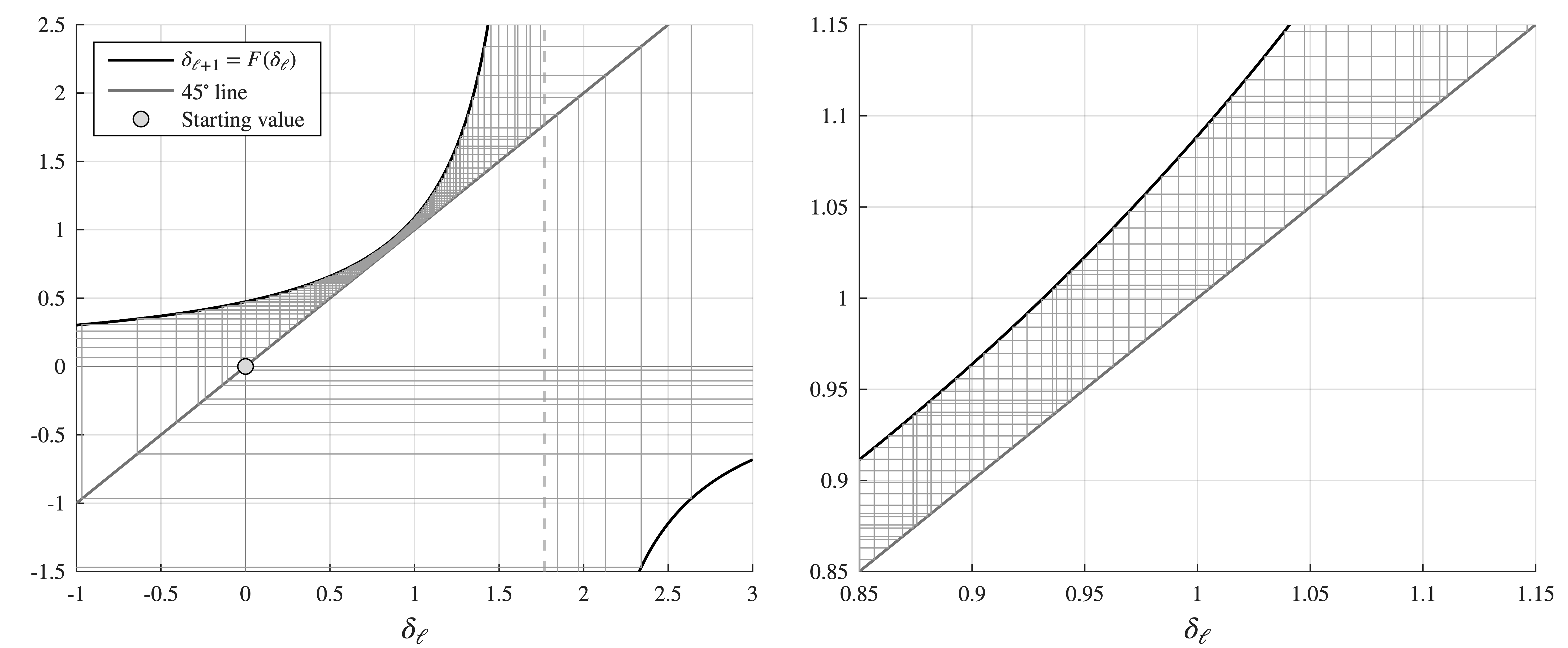}
\begin{minipage}{0.9\textwidth}
\protect\footnotesize Notes: $\gamma=0.9$ and $p=0.95$, so that $\Delta<0$.
In the left panel, the gray dot marks the starting value $\delta_0=0$, and the dashed line marks the vertical asymptote of $F$ at $\delta=(1+\gamma)/(p\chi)$.
Remaining calibration as in Figure~\ref{fig:inflation_paths}.
\end{minipage}
\label{fig:cobweb_complex}
\end{figure}

As already alluded to, this need not be the case for all calibrations. When the function $F$ does not intersect the $45^o$ line, the recurrence \eqref{eq:delta_index} has no fixed point in $\mathbb{R}$. This happens whenever $\Delta<0$, so that the roots of the characteristic equation of \eqref{eq:AR2_u_ell} are complex conjugates. This situation is illustrated in Figure \ref{fig:cobweb_complex}. Loosely speaking, this absence of a crossing point is the underpinning behind the oscillations documented in \cite{carlstrom2015inflation}. We describe this phenomenon formally in Proposition \ref{prop:index_complex}. 

\begin{prop}
\label{prop:index_complex}
Assume that $\Delta<0$ and let $\theta=\arccos\left((1+\gamma)/(2\sqrt{p\chi\gamma})\right)\in(0,\pi/2)$. Then $p>\pbar$ and
\begin{align*}
u_\ell=(p\chi\gamma)^{\ell/2}\frac{\sin\left((\ell+1)\theta\right)}{\sin\theta},\qquad \delta_\ell=\sqrt{\frac{\gamma}{p\chi}}\,\frac{\sin(\ell\theta)}{\sin\left((\ell+1)\theta\right)}.
\end{align*}
For every exit promise in the sense of Definition \ref{def:exit_promise}, the impact allocation does not converge as $\ell\to\infty$. More specifically:
\begin{enumerate}[(i)]
    \item If $\pi^e\neq\pi^{e,\ast}$, then $|\tilde\pi_t(\ell)|\to\infty$ along the horizons at which the truncated equilibrium exists.
    \item If $\pi^e=\pi^{e,\ast}$, then $\tilde\pi_t(\ell)=(\delta_\ell-1)\mu$. If $\theta/\pi$ is irrational, the truncated equilibrium exists at every horizon, and $\tilde\pi_t(\ell)$ is unbounded but has bounded subsequences. If $\theta/\pi=a/b$ is rational, with $a,b$ coprime, the truncated equilibrium does not exist at the horizons $\ell=nb-1$, $n\geq1$, and $\tilde\pi_t(\ell)$ is periodic and bounded on the other horizons.
\end{enumerate}
\end{prop}
\begin{proof}
See Online Appendix, Section D.3. Part (i) follows from \eqref{eq:pil_index}, since $v_\ell(p\chi)^{-\ell}\to(\chi-1)/(p\chi-1)>0$ while $|u_\ell|\leq(p\chi\gamma)^{\ell/2}/\sin\theta$, so that $|v_\ell/u_\ell|$ grows at least like $(p\chi/\gamma)^{\ell/2}$. In part (ii), at a horizon with $u_\ell=0$ we have $u_{\ell-1}\neq0$, so that Cramer's rule shows that the singular system has no solution when $\mu\neq0$.
\end{proof}
Proposition \ref{prop:index_complex} separates two forces. Since complex roots require $p\chi>1$, every promise other than $\pi^{e,\ast}$ loads on the excess root and explodes. Under $\pi^{e,\ast}$, the common modulus of the two roots cancels and the backward mapping rotates by $\theta$ at each step: it is this rotation, not an expansion, that prevents convergence. In terms of Definition \ref{def:criticality}, the kept root $\gamma/r_1$ and the excess root $\gamma/r_2$ are complex conjugates with the same modulus: the root that describes inflation inertia cannot be told apart from the root that the exit promise has to neutralize. This is why no fixed promise can work here.

\begin{figure}[!htbp]
\centering
\caption{Regions in parameter space with indexation only}
\extfig[width=0.7\textwidth]{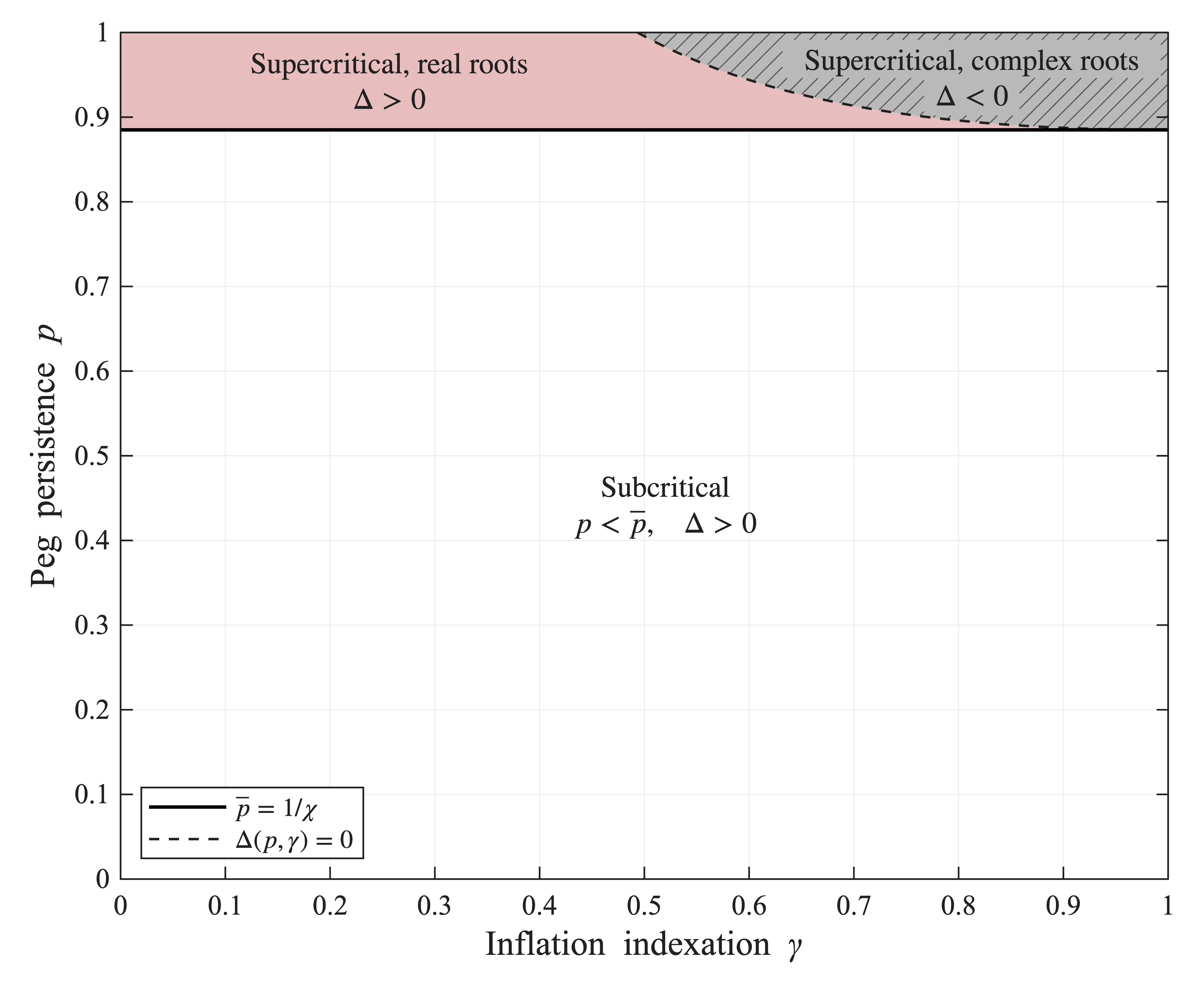}
\begin{minipage}{0.7\textwidth}
\protect\footnotesize Notes: The impact allocation converges for any fixed exit promise in the white region, only for $\pi^{e,\ast}$ in the light pink region, and for none in the gray region.
The calibration in Figure~\ref{fig:inflation_paths} gives $\bar p \simeq 0.885$.
\end{minipage}
\label{fig:index_regions_1}
\end{figure}

The bottom line at this point is that the interplay of exogenous and endogenous persistence through the parameters $p$ and $\gamma$ matters a great deal to understand the stability properties of the model. In order to visualize this, we depict the three possibilities that we have studied up until now in Figure \ref{fig:index_regions_1} as a function of these two parameters. Notice that, as is guaranteed from Proposition \ref{prop:index_complex}, the region with complex eigenvalues is a strict subset of the supercritical region. 

Before moving on to the full framework with both indexation and habits, we briefly describe how our results help clarify the puzzles documented in \cite{carlstrom2015inflation} and we explicitly spell out the conditions under which they can or cannot arise.

\subsection{Relation to \cite{carlstrom2015inflation}}

\cite{carlstrom2015inflation} study deterministic interest rate pegs of duration $T$, followed by a Taylor rule, in New Keynesian models with inflation indexation. They document a ``reversal puzzle'': initial inflation becomes arbitrarily large as $T$ approaches a critical value, then switches sign and becomes arbitrarily negative, and these reversals recur as $T$ increases. They find numerically that reversals occur if and only if the two explosive eigenvalues of the dynamics during the peg are complex. Our framework nests their experiment as the special case $p=1$, with $\ell=T$, and clarifies it. Since $\pbar<1$, a deterministic peg is always supercritical. With $p=1$, the term $(1-p)$ in \eqref{eq:v_ell} vanishes, so that $v_\ell=\chi^\ell$, and the impact allocation is a closed-form function of $\ell$, which can be evaluated at non-integer durations.

\begin{prop}
\label{prop:cfp}
Let $p=1$ and $\gamma_c\defeq2\chi-1-2\sqrt{\chi(\chi-1)}\in(0,1)$.
\begin{enumerate}[(i)]
\item If $\gamma<\gamma_c$, the roots are real. For every exit promise $\pi^e\neq\pi^{e,\ast}$, $|\tilde\pi_t(\ell)|$ grows at rate $(\chi/r_1)^\ell$, while under $\pi^{e,\ast}$ the impact allocation converges. In both cases, $\tilde\pi_t(\ell)$ is a continuous function of $\ell\in[1,\infty)$.
\item If $\gamma>\gamma_c$, the roots are complex. For every exit promise, $\tilde\pi_t(\ell)$, viewed as a function of $\ell\in[1,\infty)$, has poles at
\begin{align*}
\ell_k=\frac{k\pi}{\theta}-1,\qquad k=1,2,\dots,
\end{align*}
with at most one exception, and it changes sign across each pole. Under $\pi^{e,\ast}$ there is no exception. The poles do not depend on the promise, and they are evenly spaced, with spacing $\pi/\theta$.
\end{enumerate}
\end{prop}
\begin{proof}
See Online Appendix, Section D.4.
\end{proof}
Part (i) shows that the forward guidance puzzle, the exponential growth of initial inflation in the duration of the peg, is the expansion of a supercritical trap whose excess root is not neutralized. Under the selected promise, it disappears. Part (ii) shows that the reversal puzzle is a different phenomenon: the non-integer asymptotes of (a simplified version of ) \cite{carlstrom2015inflation} are the zeros of $u_\ell=(\sqrt{\chi\gamma})^\ell\sin((\ell+1)\theta)/\sin\theta$, which do not depend on the promise. Using numerical experiments, they provide convincing evidence that complex roots are necessary and sufficient for reversals. Proposition \ref{prop:cfp} establishes this in the present model, and shows that complex roots appear once indexation exceeds an explicit threshold $\gamma_c$. It also shows that no fixed exit promise can rid the model of these oscillations. \cite{carlstrom2015inflation} attribute reversals to the fact that, with indexation, terminal inflation depends on initial inflation. Proposition \ref{prop:index_complex} shows that this dependence is not the issue: reversals survive when terminal inflation is promised independently of the inherited state, because they reflect the confusion between the root kept by backward induction and the excess root.


Our framework also separates the reversals that \cite{carlstrom2015inflation} obtain with a deterministic exit from those that they report with a stochastic exit and no indexation (their Section 4.3). In the latter case, the critical expected durations at which their minimum state variable solution switches sign are a more general version (that allows for a dynamic Phillips curve) of the threshold $\pbar$ of Section \ref{sec:without_endo}, expressed in expected durations.\footnote{With a forward-looking Phillips curve and $\beta=1$, as in their example, the threshold is the smaller root of $1-p(2+\kappa/\sigma)+p^2=0$ in their notation. With $\kappa/\sigma=0.025$, this gives expected durations $1/(1-\pbar)=6.84$ and $\pbar/(1-\pbar)=5.84$, the equivalent of their $N_{crit}$ and $T_{crit}$ for a model with a backward-looking Phillips curve.} These sign switches involve real roots. They arise because the minimum state variable solution with $\ell=\infty$ is used beyond the threshold, where, as shown in Section \ref{sec:without_endo} and in \cite{Ma2026clearing}, it is not the limit of the truncated economy unless the promise is the selected one.


At this point, the main take-away of this section is that complex eigenvalues go hand in hand with unstable reversals. However, this is because the current model needs exactly one eigenvalue on either side of the unit circle to be subcritical. This cannot possibly happen with complex eigenvalues that share a modulus. This opens the door to the following consideration: what about a model that has one more endogenous state variable, so that both complex eigenvalues can be kept as part of the stable solution? The experiments in \cite{carlstrom2015inflation} are largely numerical and cannot help in answering that question. Accordingly, in the next section we leverage the model with both indexation and habits to show that complex eigenvalues are necessary, but not sufficient to generate unstable oscillations.   

\section{Complex roots without unstable reversals}
\label{sec:indexation}

Sections \ref{sec:without_endo} and \ref{sec:index_only} show that, with at most one state variable, complex roots go hand in hand with the failure of every exit promise. With one state, the dynamics during the peg have two nonzero roots. The smaller one describes how the economy responds to its own past and is kept by backward induction. In a supercritical trap, the larger one is the excess root that the exit promise has to neutralize. When the two roots are complex, they are conjugates with the same modulus, so that the root that is kept cannot be told apart from the excess root. The same is true in the model with habits only, which is the other model with a single state variable.\footnote{With $h>0$ and $\gamma=0$, the backward recursion is $\delta_\ell=h/(d(p)-p\chi_h\delta_{\ell-1})$ with $\delta_0$ the coefficient on the habit stock in \eqref{eq:exit_general}, and complex roots imply $p>\pbar(h)$, exactly as in Proposition \ref{prop:index_complex}. See Online Appendix, Section E.3.} To show that the problem lies in this confusion and not in complex roots as such, we need a model with at least two state variables. We therefore now consider the general model with $h,\gamma\in(0,1)$. The Euler equation remains the only forward-looking equilibrium condition, so that Proposition \ref{prop:selection} applies, even though the policy functions now depend on the roots of a cubic.

\subsection{Backward induction with two state variables}

In the peg equation \eqref{eq:peg_general}, the term $\vartheta\tilde\pi_s$ collects the two effects of current inflation on expectations: it raises expected inflation during the peg through indexation, and it lowers exit consumption through \eqref{eq:exit_general}. Together with the Phillips curve \eqref{eq:NKPC_c}, equation \eqref{eq:peg_general} implies that consumption during the peg is a linear function of the two states, $\tilde c_s=a_k\tilde c_{s-1}+b_k\tilde\pi_{s-1}+\text{intercept}$, when $k$ peg periods remain at most. Matching coefficients delivers the two-dimensional counterpart of the recursion \eqref{eq:delta_index}, which is a version of the linear time iteration of \cite{Rendahl2025linear}:
\begin{align}
\label{eq:ab_recursion}
a_k&=\frac{h-\zeta_1q_{k-1}}{d(p)-p\chi_ha_{k-1}-\zeta_0q_{k-1}},\qquad b_k=\frac{\gamma q_{k-1}}{d(p)-p\chi_ha_{k-1}-\zeta_0q_{k-1}},\nonumber\\ q_{k-1}&\defeq p\chi_hb_{k-1}+\vartheta,
\end{align}
with initial conditions $a_0=\delta_0$ and $b_0=-\gamma/\zeta_0$ given by the exit allocation \eqref{eq:exit_general}, as long as the denominators do not vanish. When $h=0$, $a_k=0$ for all $k$, and $\gamma+\kbar b_k$ is the coefficient $\delta_k$ of Proposition \ref{prop:index_recursion}. The behavior of the recursion as $k$ grows is governed by the three nonzero roots $\omega_1,\omega_2,\omega_3$ of the cubic $Q_p$ in \eqref{eq:Q_general}. With two state variables and $|\omega_2|<|\omega_3|$, backward induction keeps the two smallest roots, $\omega_1$ and $\omega_2$, and in a supercritical trap $\omega_3$ is inside the unit circle and is the excess root.

Proposition \ref{prop:selection}(i) implies that a real root can cross the unit circle at $z=1$ only at $\pbar(h)$. The following lemma shows that, under an explicit condition, no other crossing occurs, so that the threshold separates subcritical and supercritical traps exactly as in Sections \ref{sec:without_endo} and \ref{sec:index_only}. Define
\begin{align*}
\Xi(x)&\defeq x^2-\mathcal{B}x+\mathcal{C},\qquad \mathcal{B}\defeq h+\gamma(1+h)-\gamma h\delta_0,\\
\mathcal{C}&\defeq\gamma h\left[1+h-\delta_0+\gamma(1-h)\right],\qquad x_c\defeq\frac{1+h-\delta_0+\gamma(1-h)}{2-\delta_0}.
\end{align*}
The following Lemma guarantees that the threshold $\pbar(h)$ is the relevant one to separate sub- from super-critical liquidity traps:
\begin{lemma}
\label{lem:index_count}
Let $h,\gamma\in(0,1)$ and $p\in(0,1]$.
\begin{enumerate}[(i)]
\item $Q_p(-1)<0$, and at $p=\pbar(h)$ the roots of $Q_p$ are exactly $1$, $h$ and $\gamma$.
\item $Q_p$ has a pair of complex conjugate roots on the unit circle if and only if $x=p\chi_h$ satisfies $\Xi(x)=0$ and $x>x_c$.
\item Suppose that $\Xi$ has no root in $(x_c,\chi_h]$. Then the trap is subcritical (exactly two roots of $Q_p$ inside the unit circle) for every $p<\pbar(h)$, and supercritical (all three roots inside) for every $p\in(\pbar(h),1]$. In particular, the three roots of the post-exit polynomial $P=Q_1$ lie inside the unit circle.
\end{enumerate}
\end{lemma}
\begin{proof}
See Online Appendix, Section E.1.
\end{proof}
By parts (i) and (ii), the condition in part (iii) is equivalent to Assumption \ref{ass:roots}(b). It is explicit and easy to check. Since $\Xi(x_c)>0$, it holds in particular whenever $\mathcal{B}^2<4\mathcal{C}$ or $\mathcal{B}\leq2x_c$, two conditions that involve $h$, $\gamma$ and $\sigma\eta\cbar$ but not $\kappa$. For the calibration of Figure \ref{fig:inflation_paths}, the condition holds for every $h\in(0,1)$ as long as $\gamma<0.956$. For stronger indexation and habits, the condition fails. At $h=0.9$ and $\gamma=0.96$, a complex pair leaves the unit circle at $p\approx0.958$ and reenters it at $p\approx0.983$: in between, the trap is neither subcritical nor supercritical. At $\gamma=0.97$, it does not reenter, and our exit promises are not well defined. Our classification excludes this region.

Whether the coefficients $(a_\ell,b_\ell)$ converge, and what happens for promises other than $\pi^{e,\ast}$, depends on the configuration of the roots. Because the Euler equation is the only forward-looking condition, the truncated equilibrium can be solved exactly at every horizon, in the same way as the auxiliary sequence $u_\ell$ of Section \ref{sec:index_only}. For $j=1,2,3$, let
\begin{align*}
\rho_j\defeq\frac{\zeta_0\omega_j-\zeta_1}{\omega_j-\gamma},\qquad \theta_j\defeq\frac{\omega_j(\omega_j-\zeta_1/\zeta_0)}{\omega_j-\gamma},
\end{align*}
so that $(c_s,\pi_s)=(1,\rho_j)\,\omega_j^s$ solves the dynamics during the peg. It will be useful to define, with indices taken modulo 3,
\begin{align*}
&s_j\defeq\rho_{j+2}-\rho_{j+1},\qquad A_j\defeq\omega_{j+1}\rho_{j+2}-\omega_{j+2}\rho_{j+1},\\ &B_j\defeq\omega_{j+2}-\omega_{j+1},\qquad U_\ell\defeq\sum_{j=1}^3\theta_j\omega_j^\ell s_j.
\end{align*}

\begin{prop}
\label{prop:index_convergence}
Assume that $h,\gamma\in(0,1)$, $\gamma\neq\delta_0$, $p\neq\pbar(h)$, that the roots $\omega_1,\omega_2,\omega_3$ of $Q_p$ are distinct, and that Assumption \ref{ass:roots}(b) holds, so that every exit promise has a unique convergent continuation after exit (Lemma \ref{lem:index_count}(iii)). Then $N\defeq\sum_j\omega_js_j\neq0$, and the truncated equilibrium of horizon $\ell$ exists and is unique if and only if $U_\ell\neq0$. At every such horizon,
\begin{align}
\label{eq:ab_exact}
a_\ell&=\frac{\sum_j\theta_j\omega_j^\ell A_j}{U_\ell},\qquad b_\ell=\frac{\sum_j\theta_j\omega_j^\ell B_j}{U_\ell},\nonumber\\
\tilde c_t(\ell)&=(1-a_\ell)c^P-b_\ell\pi^P-\frac{N}{U_\ell}\,\frac{\sigma(1-h)}{1-p\chi_h}\left(\pi^e-\pi^{e,\ast}\right),
\end{align}
where $(c^P,\pi^P)$ is the peg rest point for the promise $\pi^e$:
\begin{align*}
\pi^P=\frac{(1-p)\chi_h\pi^e+(1-p)\kappa_gg+(\chi_h-1)\mu}{1-p\chi_h},\qquad c^P=\frac{(1-\gamma)\pi^P-\kappa_gg}{\kbar}.
\end{align*}
Then it follows that:
\begin{enumerate}[(i)]
\item If the trap is subcritical, $|\omega_2|<1<|\omega_3|$, then $(a_\ell,b_\ell)\to(a,b)\defeq(A_3/s_3,B_3/s_3)$ and $N/U_\ell\to0$, so that the impact allocation converges to $(1-a)c^P-b\pi^P$ for every exit promise.
\item If the trap is supercritical and $|\omega_2|<|\omega_3|$, then $(a_\ell,b_\ell)\to(a,b)$ at rate $|\omega_2/\omega_3|^\ell$, while $|N/U_\ell|\to\infty$ at rate $|\omega_3|^{-\ell}$. The impact allocation converges if and only if $\pi^e=\pi^{e,\ast}$, and the limit is $(1-a)c^P+b\mu$.
\item If $\omega_2$ and $\omega_3$ are complex conjugates inside the unit circle and $|\omega_1|<|\omega_2|$, then $b_\ell$ has no limit. For every promise $\pi^e\neq\pi^{e,\ast}$, the impact allocation is unbounded. For $\pi^e=\pi^{e,\ast}$, it does not converge, except for at most one value of $g/\mu$.
\end{enumerate}
In cases (i) and (ii), the kept roots $\omega_1,\omega_2$ may be real or complex conjugates, in which case $a$ and $b$ are real and $(a_\ell,b_\ell)$ converge with damped oscillations. Under these assumptions, cases (i)--(iii) are exhaustive, except for non-generic configurations in which two roots that are not conjugates share the same modulus.
\end{prop}
\begin{proof}
See Online Appendix, Section E.2.
\end{proof}
Equation \eqref{eq:ab_exact} is the two-state counterpart of $\delta_\ell=\gamma u_{\ell-1}/u_\ell$: the policy coefficients are ratios of exponential sums, and their limits are determined by which root dominates $U_\ell$. In both cases (i) and (ii), $U_\ell$ is dominated by the term in $\omega_3$, either because it grows or because it decays more slowly than the other two. The limiting coefficients are therefore the same, and they only depend on the two kept roots. The promise enters through a single term, proportional to $N/U_\ell$, which vanishes below the threshold and explodes above it. When $\omega_2$ and $\omega_3$ are complex conjugates, the two dominant terms of $U_\ell$ have the same modulus and rotate, exactly as in Proposition \ref{prop:index_complex}. Finally, $N\neq0$ follows from the fact that the points $(\omega_j,\rho_j)$ lie on the hyperbola $(\omega-\gamma)\rho=\zeta_0\omega-\zeta_1$, and no three distinct points of a non-degenerate hyperbola are aligned.

Proposition \ref{prop:index_convergence} separates the two roles that complex roots play in Section \ref{sec:index_only}. Complex roots among the kept roots only add damped oscillations to the convergence of the policy coefficients, both below and above the threshold. What makes every exit promise fail is a complex pair that straddles the kept and the additional roots, as in case (iii). With a single state variable, this is the only possible configuration of complex roots, which is why Proposition \ref{prop:index_complex} ties complex roots to the failure of selection, and why the reversals of \cite{carlstrom2015inflation} cannot be cured by a fixed promise.

\begin{figure}[htbp]
\centering
\caption{Regions in parameter space with habits and price indexation ($\gamma=0.8$)}
\extfig[width=\textwidth]{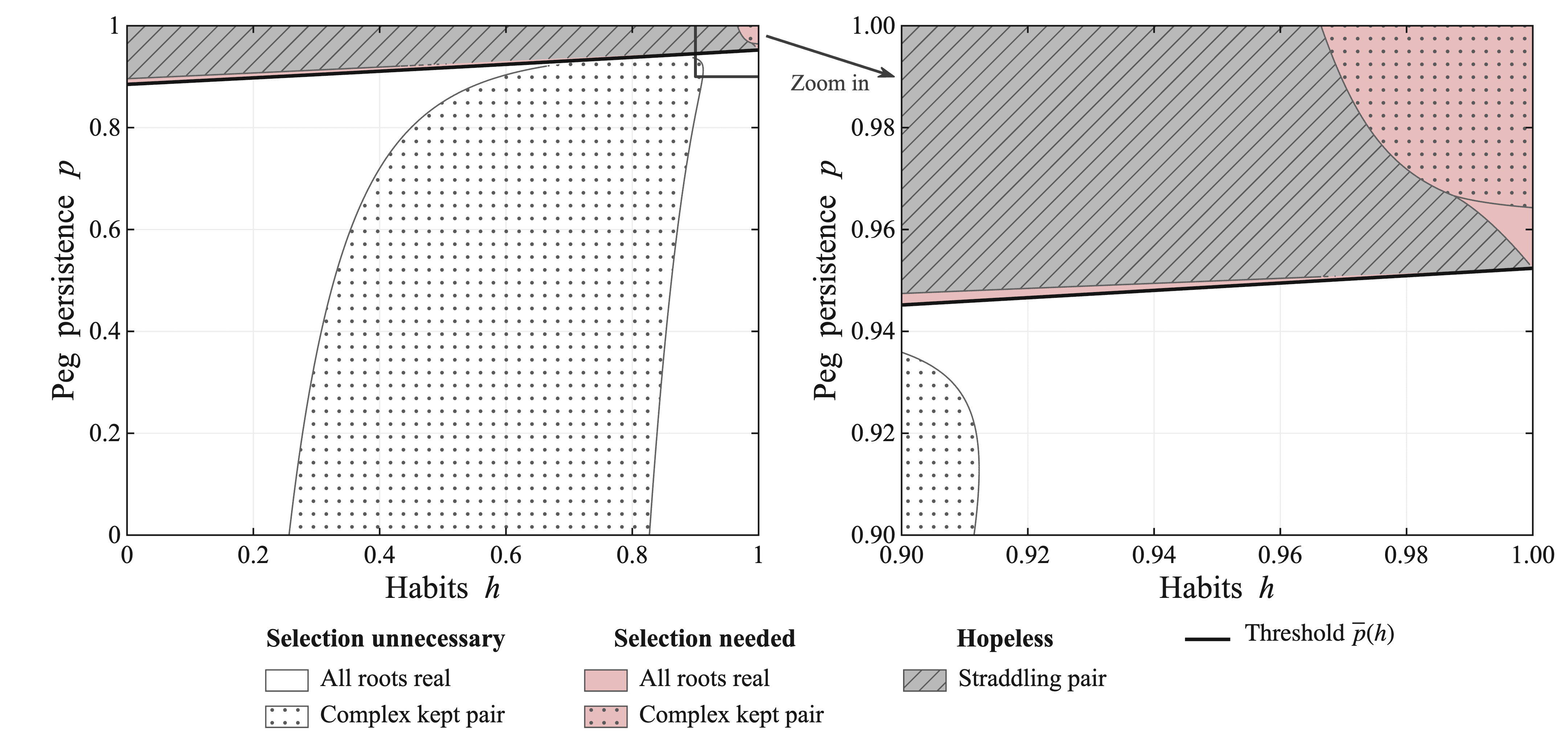}
\begin{minipage}{0.95\textwidth}
\protect\footnotesize Notes: Classification of the roots of $Q_p$ in \eqref{eq:Q_general}.
The solid black line marks the threshold $\pbar(h)=1/\chi_h$, and the thin gray curves separate root configurations.
The right panel enlarges the boxed region. Remaining calibration as in Figure~\ref{fig:inflation_paths}.
\end{minipage}
\label{fig:index_regions}
\end{figure}

In Figure \ref{fig:index_regions}, we illustrate the different regions that arise for $\gamma=0.8$. The subcritical region covers about 92\% of the $(h,p)$ square, and complex kept roots account for about half of it. In this band, the policy coefficients converge with damped oscillations, and every exit promise yields a well-defined limit. Going back to the distinction established at the end of the introduction, equilibrium selection is \textit{unnecessary} for convergence in that configuration, although the promise still affects the level of the limit.

Above the critical threshold, a thin band with real roots lies just above $\pbar(h)$. Notice also a region with a complex kept pair in the supercritical region, when both exogenous persistence and habits are high. At $h=0.99$ and $p=0.985$, for instance, the roots are $0.878\pm0.126\,\mathrm{i}$ and $0.972$. The corner is small, but it is enough to show that complex roots and the failure of equilibrium selection are distinct phenomena. For these two cases, equilibrium selection is \textit{needed}. That being said, most of the supercritical region (about 90\% of it) features a straddling pair. In this configuration, just as in Section \ref{sec:index_only}, selecting a fixed exit promise is \textit{hopeless}.

\section{Conclusion}
\label{sec:conclusion}

In this paper, we have clarified what can and cannot happen in a persistent interest rate peg. Most if not all of the analytical literature on the topic has focused on what happens below and above a certain threshold for exogenous persistence. Perhaps the most intriguing finding in the existing literature is that the effects of monetary and fiscal policy in New Keynesian models can switch signs dramatically depending on whether the economy is in a subcritical/supercritical liquidity trap. In this paper we have shown how to put these results on a firmer footing. 

In order to do that, we have placed the emphasis on equilibrium selection once the peg is over. In the process, we uncovered the fact that the puzzling effects of fiscal policy in the standard New Keynesian model are not due to new mechanisms but instead rest on systematic promises of lower inflation upon exit from the liquidity trap. We have also shown precisely under which conditions the effects of monetary policy through an interest rate peg can produce puzzling outcomes, and when these can be cured by inflation promises that are fixed across horizons, exit dates and inherited states. In order to guide further explorations of interest rate pegs in the future, we have derived precise conditions under which such inflation promises are $(i)$ unnecessary, $(ii)$ needed, or even $(iii)$ hopeless.


\begin{thebibliography}{100}
\bibitem[Armenter(2018)]{Armenter2018perils} Armenter, R. (2018). The perils of nominal targets. \textit{The Review of Economic Studies}, 85(1), 50--86.
\bibitem[Aruoba et~al.(2018)]{Aruoba2018} Aruoba, B., Cuba-Borda, P., \& Schorfheide, F. (2018). Macroeconomic dynamics near the ZLB: A tale of two countries. \textit{The Review of Economic Studies}, 85, 87--118.
\bibitem[Ascari \& Mavroeidis(2022)]{Ascari2022unbearable} Ascari, G. \& Mavroeidis, S. (2022). The unbearable lightness of equilibria in a low interest rate environment. \textit{Journal of Monetary Economics}, 127, 1--17.
\bibitem[Ascari et~al.(2023)]{ascari2023coherence} Ascari, G., Mavroeidis, S., \& McClung, N. (2023). Coherence without rationality at the zero lower bound. \textit{Journal of Economic Theory}, 214, 105745.
\bibitem[Benhabib et~al.(2001)]{Benhabib2001perils} Benhabib, J., Schmitt-Groh\'e, S., \& Uribe, M. (2001). The perils of Taylor rules. \textit{Journal of Economic Theory}, 96(1-2), 40--69.
\bibitem[Benigno \& Fornaro(2018)]{Benigno2018stagnation} Benigno, G. \& Fornaro, L. (2018). Stagnation traps. \textit{The Review of Economic Studies}, 85(3), 1425--1470.
\bibitem[Bilbiie(2022)]{bilbiie2022neo} Bilbiie, F. O. (2022). Neo-Fisherian policies and liquidity traps. \textit{American Economic Journal: Macroeconomics}, 14(4), 378--403.
\bibitem[Bilbiie(2025)]{Bilbiie2025monetary} Bilbiie, F. O. (2025). Monetary policy and heterogeneity: An analytical framework. \textit{The Review of Economic Studies}, 92(4), 2398--2436.
\bibitem[Borcea et~al.(2011)]{Borcea2011parametric} Borcea, J., Friedland, S., \& Shapiro, B. (2011). Parametric Poincar\'e--Perron theorem with applications. \textit{Journal d'Analyse Math\'ematique}, 113, 197--225.
\bibitem[Caramp \& Singh(2023)]{Caramp2023bond} Caramp, N. \& Singh, S. R. (2023). Bond premium cyclicality and liquidity traps. \textit{Review of Economic Studies}, 90(6), 2822--2879.
\bibitem[Carlstrom et~al.(2014)]{carlstrom2014fiscal} Carlstrom, C. T., Fuerst, T. S., \& Paustian, M. (2014). Fiscal multipliers under an interest rate peg of deterministic versus stochastic duration. \textit{Journal of Money, Credit and Banking}, 46(6), 1293--1312.
\bibitem[Carlstrom et~al.(2015)]{carlstrom2015inflation} Carlstrom, C. T., Fuerst, T. S., \& Paustian, M. (2015). Inflation and output in New Keynesian models with a transient interest rate peg. \textit{Journal of Monetary Economics}, 76, 230--243.
\bibitem[Christiano et~al.(2011)]{christiano2011government} Christiano, L., Eichenbaum, M., \& Rebelo, S. (2011). When is the government spending multiplier large? \textit{Journal of Political Economy}, 119(1), 78--121.
\bibitem[Clarida et~al.(1999)]{Clarida1999science} Clarida, R., Gal\'i, J., \& Gertler, M. (1999). The science of monetary policy: A New Keynesian perspective. \textit{Journal of Economic Literature}, 37(4), 1661--1707.
\bibitem[Cochrane(2017)]{Cochrane2017new} Cochrane, J. H. (2017). The New-Keynesian liquidity trap. \textit{Journal of Monetary Economics}, 92, 47--63.
\bibitem[Cuba-Borda \& Singh(2024)]{Cuba2024understanding} Cuba-Borda, P. \& Singh, S. R. (2024). Understanding persistent ZLB: Theory and assessment. \textit{American Economic Journal: Macroeconomics}, 16(3), 389--416.
\bibitem[Del Negro et~al.(2023)]{Del2023forward} Del Negro, M. and Giannoni, M. and Patterson, C. (2023). The forward guidance puzzle. \textit{Journal of Political Economy Macroeconomics}, 1(1), 43--79.
\bibitem[Eggertsson(2011)]{eggertsson2011fiscal} Eggertsson, G. B. (2011). What fiscal policy is effective at zero interest rates? \textit{NBER Macroeconomics Annual}, 25(1), 59--112.
\bibitem[Eggertsson \& Singh(2019)]{Eggertsson2019loglinear} Eggertsson, G. B. \& Singh, S. R. (2019). Log-linear approximation versus an exact solution at the ZLB in the New Keynesian model. \textit{Journal of Economic Dynamics and Control}, 105, 21--43.
\bibitem[Eggertsson et~al.(2021)]{eggertsson2021toolkit} Eggertsson, G. B., Egiev, S. K., Lin, A., Platzer, J., \& Riva, L. (2021). A toolkit for solving models with a lower bound on interest rates of stochastic duration. \textit{Review of Economic Dynamics}, 41, 121--173.
\bibitem[Eggertsson \& Woodford(2003)]{eggertsson2003optimal} Eggertsson, G. B. \& Woodford, M. (2003). The zero bound on interest rates and optimal monetary policy. \textit{Brookings Papers on Economic Activity}, 2003(1), 139--211.
\bibitem[Elaydi(2005)]{Elaydi2005introduction} Elaydi, S. (2005). \textit{An Introduction to Difference Equations}. Springer.
\bibitem[Gerke et~al.(2017)]{Gerke2017interest} Gerke, R., Giesen, S., Kienzler, D., \& Tenhofen, J. (2017). Interest-rate pegs, central bank asset purchases and the reversal puzzle. Deutsche Bundesbank Discussion Paper 21/2017.
\bibitem[Gerke et~al.(2020)]{Gerke2020interest} Gerke, R., Giesen, S., \& Kienzler, D. (2020). Interest rate pegs and the reversal puzzle: On the role of anticipation. Deutsche Bundesbank Discussion Paper 50/2020.
\bibitem[Guerrieri \& Iacoviello(2015)]{guerrieri2015occbin} Guerrieri, L. \& Iacoviello, M. (2015). OccBin: A toolkit for solving dynamic models with occasionally binding constraints easily. \textit{Journal of Monetary Economics}, 70, 22--38.
\bibitem[Heathcote \& Perri(2018)]{Heathcote2018wealth} Heathcote, J. \& Perri, F. (2018). Wealth and volatility. \textit{The Review of Economic Studies}, 85(4), 2173--2213.
\bibitem[Hills \& Nakata(2018)]{Hills2018fiscal} Hills, T. S. \& Nakata, T. (2018). Fiscal multipliers at the zero lower bound: The role of policy inertia. \textit{Journal of Money, Credit and Banking}, 50, 155--172.
\bibitem[Holden(2023)]{Holden2023existence} Holden, T. D. (2023). Existence and uniqueness of solutions to dynamic models with occasionally binding constraints. \textit{Review of Economics and Statistics}, 105(6), 1481--1499.
\bibitem[Kerr \& King(1996)]{Kerr1996limits} Kerr, W. \& King, R. G. (1996). Limits on interest rate rules in the IS model. \textit{Federal Reserve Bank of Richmond Economic Quarterly}, 82(2), 47--75.
\bibitem[Ma \& Roulleau-Pasdeloup(2026)]{Ma2026clearing} Ma, H. \& Roulleau-Pasdeloup, J. (2026). A step towards a solution to the confidence-driven liquidity trap morass. arXiv preprint arXiv:2511.04782.
\bibitem[Mertens \& Ravn(2014)]{mertens2014fiscal} Mertens, K. R. S. M. \& Ravn, M. O. (2014). Fiscal policy in an expectations-driven liquidity trap. \textit{The Review of Economic Studies}, 81(4), 1637--1667.
\bibitem[Miyamoto et~al.(2018)]{Miyamoto2018} Miyamoto, W., Nguyen, T. L., \& Sergeyev, D. (2018). Government spending multipliers under the zero lower bound: Evidence from Japan. \textit{American Economic Journal: Macroeconomics}, 10, 247--277.
\bibitem[Murakami et~al.(2026)]{Murakami2026restoring} Murakami, D., Shchapov, I., \& Zhang, Y. (2026). Restoring existence and uniqueness at the effective lower bound with simple fiscal policy. \textit{Journal of Economic Dynamics and Control}, 105336.
\bibitem[Nakata \& Schmidt(2022)]{Nakata2022expectations} Nakata, T. \& Schmidt, S. (2022). Expectations-driven liquidity traps: Implications for monetary and fiscal policy. \textit{American Economic Journal: Macroeconomics}, 14, 68--103.
\bibitem[Rendahl(2025)]{Rendahl2025linear} Rendahl, P. (2025). A transparent approach to solving linear rational expectation models. \textit{Economica}, 92(368), 1211--1230.
\bibitem[Rotemberg(1982)]{rotemberg1982sticky} Rotemberg, J. J. (1982). Sticky prices in the United States. \textit{Journal of Political Economy}, 90(6), 1187--1211.
\bibitem[Schmidt(2017)]{Schmidt2017fiscal} Schmidt, S. (2017). Fiscal activism and the zero nominal interest rate bound. \textit{Journal of Money, Credit and Banking}, 49, 695--732.
\bibitem[Schmitt-Groh\'e \& Uribe(2017)]{Schmitt2017liquidity} Schmitt-Groh\'e, S. \& Uribe, M. (2017). Liquidity traps and jobless recoveries. \textit{American Economic Journal: Macroeconomics}, 9(1), 165--204.
\bibitem[Werning(2011)]{Werning2011managing} Werning, I. (2011). Managing a liquidity trap: Monetary and fiscal policy. NBER Working Paper 17344.
\bibitem[Wieland(2018)]{wieland2018state} Wieland, J. F. (2018). State-dependence of the zero lower bound government spending multiplier. Working paper, University of California San Diego.
\bibitem[Wieland(2019)]{wieland2019zero} Wieland, J. F. (2019). Zero lower bound government spending multipliers and equilibrium selection. Working paper, University of California San Diego.
\bibitem[Woodford(2003)]{Woodford2003interest} Woodford, M. (2003). \textit{Interest and Prices: Foundations of a Theory of Monetary Policy}. Princeton University Press.
\bibitem[Woodford(2011)]{woodford2011simple} Woodford, M. (2011). Simple analytics of the government expenditure multiplier. \textit{American Economic Journal: Macroeconomics}, 3(1), 1--35.
\bibitem[Woodford \& Xie(2022)]{Woodford2022fiscal} Woodford, M. \& Xie, Y. (2022). Fiscal and monetary stabilization policy at the zero lower bound: Consequences of limited foresight. \textit{Journal of Monetary Economics}, 125, 18--35.
\end{thebibliography}
\end{document}